\documentclass[twocolumn]{aastex701}

\shorttitle{Coherent Variability of Black Hole Accretion Flows}
\shortauthors{Georgiev et al.}

\AtBeginDocument{

}

\usepackage{xspace}
\def\m87{M87$^*$\xspace}

\usepackage{amsmath}
\usepackage{xcolor}
\usepackage[T1]{fontenc}

\begin{document}

\title{A Set of Coherent Variability Metrics to
Distinguish Accretion Flow Properties
from Synthetic Images of Black Holes}

\author{Boris Georgiev}
\affiliation{Steward Observatory and Department of Astronomy, University of Arizona, 933 N. Cherry Ave., Tucson, AZ 85721, USA}
\email{borisgeorgiev@arizona.edu} 

\author{Avery E. Broderick}
\affiliation{Perimeter Institute for Theoretical Physics, 31 Caroline Street North, Waterloo, ON N2L 2Y5, Canada}
\affiliation{Department of Physics and Astronomy, University of Waterloo, 200 University Avenue West, Waterloo, ON N2L 3G1, Canada}
\affiliation{Waterloo Centre for Astrophysics, University of Waterloo, Waterloo, ON N2L 3G1, Canada}
\email{abroderick@perimeterinstitute.ca} 

\author{George N. Wong}
\affiliation{School of Natural Sciences, Institute for Advanced Study, 1 Einstein Drive, Princeton, NJ 08540, USA}
\affiliation{Princeton Gravity Initiative, Jadwin Hall, Princeton University, Princeton, NJ 08544, USA}
\email{gnwong@ias.edu} 

\author{Paul Tiede}
\affiliation{Black Hole Initiative at Harvard University, 20 Garden Street, Cambridge, MA 02138, USA}
\affiliation{Center for Astrophysics $|$ Harvard \& Smithsonian, 60 Garden Street, Cambridge, MA 02138, USA}
\email{ptiede@fas.harvard.edu} 

\author{Hung-Yi Pu}
\affiliation{Department of Physics, National Taiwan Normal University, No. 88, Sec. 4, Tingzhou Rd., Taipei 116, Taiwan, R.O.C.}
\affiliation{Center of Astronomy and Gravitation, National Taiwan Normal University, No. 88, Sec. 4, Tingzhou Road, Taipei 116, Taiwan, R.O.C.}
\affiliation{Institute of Astronomy and Astrophysics, Academia Sinica, 11F of Astronomy-Mathematics Building, AS/NTU No. 1, Sec. 4, Roosevelt Rd., Taipei 106216, Taiwan, R.O.C.}
\email{hypu@gapps.ntnu.edu.tw} 

\author{Charles F. Gammie}
\affiliation{Department of Physics, University of Illinois, 1110 West Green Street, Urbana, IL 61801, USA}
\affiliation{Department of Astronomy, University of Illinois at Urbana-Champaign, 1002 West Green Street, Urbana, IL 61801, USA}
\affiliation{NCSA, University of Illinois, 1205 W. Clark St., Urbana, IL 61801, USA}
\email{gammie@illinois.edu} 

\author{Nicholas S. Conroy}
\affiliation{Department of Astronomy, University of Illinois at Urbana-Champaign, 1002 West Green Street, Urbana, IL 61801, USA}
\affiliation{Center for Astrophysics $|$ Harvard \& Smithsonian, 60 Garden Street, Cambridge, MA 02138, USA}
\email{borisgeorgiev@arizona.edu} 

\author{Luis Lehner}
\affiliation{Perimeter Institute for Theoretical Physics, 31 Caroline Street North, Waterloo, ON N2L 2Y5, Canada}
\email{llehner@perimeterinstitute.ca}

\begin{abstract}

The structural variability of gas in event horizon-scale movies of black holes contains information about the mechanisms of accretion, plasma physics, and jet launching. In this work we construct two measurements of the coherent variability of black hole accretion flows as relevant for the source M87*: a correlation timescale and an image-averaged rotation rate. We find that these measurements depend on both a chosen averaging timescale and on the image resolution and thus focus on the variability of the shorter-timescale spiral features. From a library of GRMHD simulations, we find that the correlation timescale is $10$-$50\, GM/c^3$ and primarily informs about the size or location of the emission region. The rotation rates are about $0.8^\circ c^3/GM$, far slower than the fluid velocities of the emitting regions, and only weakly depend on the specifics of the simulations. We interpret the moving features in the image as arising from similarly moving features in the accretion flow that do not follow the fluid velocity and build confidence by testing lensing and vertical emission location effects. These results provide a strong testable prediction of GRMHD and offer a pathway towards comparing these with observations.

\end{abstract}


\section{Introduction}

Supermassive black holes are objects at the extreme limit of compactness and are well situated to answer questions about general relativity. When gas falls onto their large gravitational potential, it can reach relativistic speeds and temperatures of more than $10^{11} $ K \citep{Yuan2014}. This ionized gas can carry with it magnetic fields which order and, by extracting energy from either the accretion flow or the black hole itself, launch highly relativistic jets that extend to galactic scales \citep{BZ1977,BP1982,Tchekhovskoy2011,McKinney2012,Narayan2012, Fabian2012}. These black hole systems are incredibly bright and crucial for their galactic evolution, and are thus excellent laboratories for the study of accretion, plasma physics, and high-energy phenomena. 

\m87 is a bright radio source caused by hot plasma near the event horizon of an $M=6.5\times 10^9 M_\odot$ supermassive black hole located 16 Mpc away in the Virgo cluster \citep{M87PaperI,M87PaperII,M87PaperIII,M87PaperIV,M87PaperV,M87PaperVI}. With the second-largest angular size on the sky of about 50 $\mu$as, it is a prime target for the direct observation of strongly-lensed accreting matter. Furthermore, it has the first discovered jet, and observations at increasingly higher radio frequencies show that it extends down to event-horizon scales \citep{Curtis1918,Hada2016,Walker2018,Kim2025}.

The Event Horizon Telescope (EHT) is a very-long baseline radio interferometer observing at 230 GHz, at which \m87 is optically-thin \citep{M87PaperII}. With Earth-sized baselines, it can reach effective resolutions of about 10 $\mu$as and has observed the shadow and bright ring of polarized emission in \m87 \citep{M87PaperI,M87PaperVII}. These first observations also detected variability over the course of a week, with a ring brightness that moved from the left to the bottom of the ring. Further observations have revealed yearly variation, particularly in the polarization of the emission \citep{M872018,M872021}. The source of these variations is not definitively known due to sparse temporal coverage, but they are consistent with expected fluid turbulence \citep{M87PaperV}. 

As the dynamical timescale of M87* is $GM/c^3\approx 9$ hrs, it is expected that coherent motion in the substructure in the black hole accretion flow would be visible in timescales of weeks to months\footnote{Throughout, we use $G$ for the universal gravitational constant, and $c$ for the speed of light.}. Presumably, moving features in images originate as similarly moving features in the accretion flow; thus variability can inform about the underlying emission mechanisms, dynamics, or the black hole spacetime. 

This idea has been applied to M87* in previous work by tracking blobs of emission moving along the jet on scales of 10-1,000 $GM/c^2$ \citep{Hada2016,Walker2018}. Closer to the black hole, magnetic reconnection events could create a local spot of accelerated electrons, which either fall into the black hole or are expelled in the jet \citep{BroderickLoeb_2006a, Tiede2020, Jeter2020}. GRMHD simulations of black holes consistently create coherent features, though they aren't necessarily transported with the flow (\citealt{Conroy_2023}). 

In this work, we measure two quantities from a library of GRMHD movies, a correlation timescale and an image-averaged rotation rate, both of which are in principle measurable from EHT data, and relate them to details of the accretion flow. Besides relating physical processes to an image, these also help validate the assumptions of independent snapshots in existing analyses of EHT data \citep{M87PaperV, M87PaperVI}. Through a set of lensing and elevation test, we find results inconsistent with the idea that coherent variability is caused by features moving with the fluid velocity. 

We introduce the library of GRMHD simulations and images in \autoref{sec:corr:GRMHD} and describe the methodology of correlation measurements in \autoref{sec:corr:methodology}. We present the results applied to one simulation in \autoref{sec:corr:1sim} and to the whole library in \autoref{sec:corr:manysims}, which also explores potential origins for an unexpectedly low rotation rate. Finally, we summarize our results in \autoref{sec:conclusion}. \autoref{sec:corr:centering} explores a details of the analysis relating to centering images.

\section{GRMHD Simulations and Images of \m87}\label{sec:corr:GRMHD}

\begin{table*}
\centering
\caption{GRMHD fluid simulation parameters. $r_\text{in}$ and $r_\text{max}$ are in units of $GM/c^2$, and the cadence is in units of $GM/c^3$.}
\label{tab:corr:fluidsim}
\begin{tabular}{cccccccccc}
\hline
Label & Code & Flux & $a_*$ & $\Gamma_\text{ad}$ & $r_\text{in}$ & $r_\text{max}$ & Resolution & Cadence\\
\hline
\hline
A & KHARMA & MAD & $0$, $\pm 0.5$, $\pm 0.94$ & 4/3 & 20 & 41  & 288$\times$128$\times$128 & 5\\
A & KHARMA & SANE & $0$, $\pm 0.5$, $\pm 0.94$ & 4/3 & 10 & 20  & 288$\times$128$\times$128 & 5\\
\hline
B & \texttt{iharm} & MAD & 0.94 & 13/9 & 20 & 41  & 384$\times$192$\times$192 & 0.5\\
\hline
\end{tabular}
\end{table*}

\begin{table*}
\centering
\caption{GRMHD image parameters. The simulation $\text{A}_e$ is a MAD, $a_*=-0.5$, and is split into elevation slices. The simulation B${}_s$ is imaged using slowlight, and all others use the fastlight approximation. The field of view and resolution are in $\mu$as. Inclinations are $17^\circ$ for $a_*<0$ and $163^\circ$ for $a_*\ge 0$.}
\label{tab:corr:imagesim}
\begin{tabular}{cccccccccc}
\hline
Label &
Code &
$R_\text{high}$ &
$i$ (deg) &
Flux (Jy) &
FOV &
Res. &
Start &
End &
Cadence\\
\hline
\hline
A & \texttt{ipole} & 1, 10, 40, 160 & 17,163 & 0.5-0.56 & 200 & 0.5 & 25,000 & 30,000 & 5\\
\hline
$\text{A}_e$ & \texttt{ipole} & 40 & 17 & 0.45 & 160 & 0.5 & 5,000 & 9,000 & 5\\
\hline
B${}_s$ & \texttt{ipole} & 40 & 163 & 0.42 & 160 & 1 & 6.506.5 & 10,375.5 & 0.5,3 \\
B & \texttt{ipole} & 40 & 163 & 0.42 & 160 & 1 & 5,488 & 9,357 & 0.5,3 \\ 
\hline
\end{tabular}
\end{table*}

\begin{figure*}
    \centering
    \includegraphics[width=\textwidth]{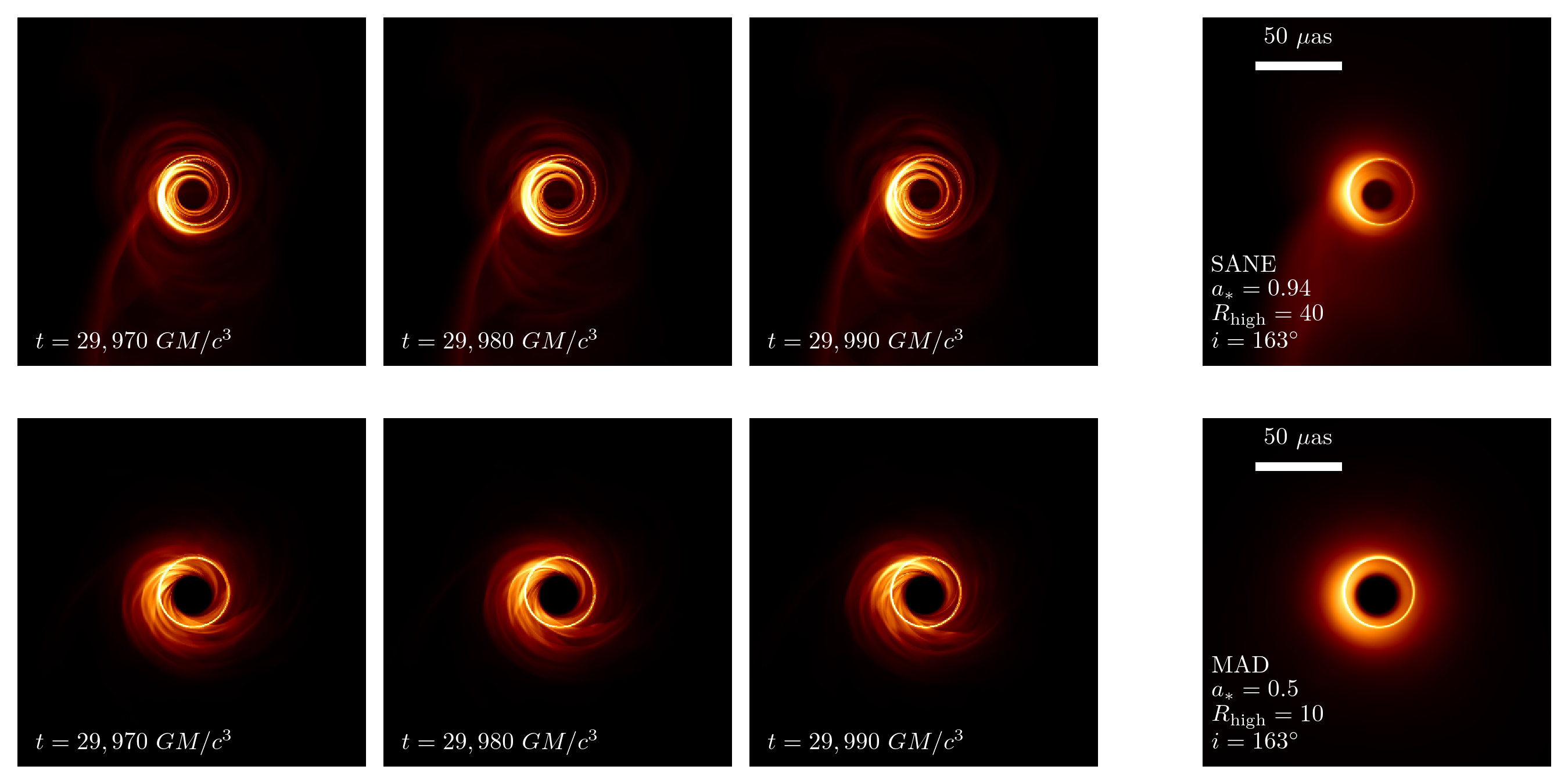}
    \caption{Example frames from the GRMHD simulation library. Shown here are a representative MAD (top) and SANE (bottom) simulation with three sequential frames (left) and the average image (right). The inclination used is nearly face-on, with frames typically showing rotating spiral features.}
    \label{fig:corr:movie}
\end{figure*}

We utilize a library of GRMHD fluid simulations which are then imaged to produce movies of \m87. For a complete description of the details of the \texttt{v3} simulations, see \citet{Dhruv2025}. We briefly summarize the components in constructing the images here.  For the fluid, we use the code KHARMA for the majority of the simulations, and \texttt{iharm3d} for a validation test \citep{Prather2021}. For ray tracing and radiative transfer, we use \texttt{ipole} \citep{ipole2018}.

The simulations model the motions of a single-population fluid acted upon by the Kerr spacetime, which is fully determined by two parameters: the mass $M$ and the dimensionless spin $a_*$. The fluid is initialized to a Fishborne-Moncrief torus \citep{FM1976} with a small seed magnetic field which naturally grows and forces matter to accrete. After of order $10^4\ GM/c^3$, the simulation enters a quasi-steady state, with gas accreting near the midplane, and a magnetically-dominated relativistic outflowing jet near the poles. 

Depending on the initial magnetic field configuration, these simulations saturate to one of two values for the magnetic flux at the event horizon. At the higher end, magnetically arrested disks (MAD) are characterized by a dynamic balance between the built up magnetic flux and the accreting material \citep{Tchekhovskoy2011}. As matter accretes, it gradually brings with it magnetic flux, which in turn slows the mass accretion rate due to magnetic pressure. When the built up magnetic flux gets strong enough, magnetic bubbles erupt, reducing the magnetic pressure, and restarting the cycle. This accretion mode is wildly variable, with thin streams of accretion and powerful jets. In contrast, standard and normal evolution (SANE) flows have insufficient magnetic flux in the accreting material, leading to a more static balance, where accretion and variability rises from MHD turbulence \citep{Narayan2012}.

The output of the fluid simulation is a set of dump files describing the density, internal energy, velocity, and magnetic field everywhere in the spatial domain at a given Kerr-Schild time. To produce an image, a screen is chosen far away enough to approximate Earth observers, and divided into pixels. From each of these, a trajectory of a ray is calculated backward in space. Then, the total emission is calculated using the polarized radiative transfer equation forward along the ray, incorporating the emission, absorption, and polarization rotation that the fluid produces along the path. Importantly, this uses the ``fastlight'' approximation, where the fluid is not allowed to evolve during the time the ray takes to reach the observer. This effect is somewhat explored in \autoref{sec:slowlight}.

The fluid simulations do not directly produce the electron distribution function required for calculating radiative coefficients. Following a standard prescription \citep{Rhigh2016,M87PaperV}, we impose a thermal distribution function with the local temperature ratio,
\begin{equation}
    \frac{T_i}{T_e}=R_{\rm high}\frac{\beta^2}{1+\beta^2}+\frac{1}{1+\beta^2},
\end{equation}
where $T_i$ is the ion temperature, $T_e$ is the electron temperature, and $\beta=P_{\rm gas}/P_{\rm mag}$ is the ratio of the gas to magnetic pressure. In the low-magnetization regions of the disk, the two species have the same temperature. However, in the highly-magnetized regions in the jet and corona, the electrons are highly non-collisional and expected to be much cooler than the ions, whose temperature ratio this prescription explicitly sets to $R_\text{high}$.

From observations of the jet in \m87, we have a strong constraint on the inclination angle, $i=17^\circ$ or $i=163^\circ$ depending on the orientation of the black hole spin and fluid rotation \citep{Mertens2016,Walker2018}. Half of these inclinations can be further excluded by the relative position angles of the brightest spot in the EHT images and the large-scale jet \citep{M87PaperV}. The other half of the images correspond to an image flip. Therefore, we take an inclination of $163^\circ$ for $a_*\ge 0$ and $17^\circ$ for $a_*< 0$. The latter of these has the black hole spin axis pointing away from the observer, and the angular momentum of the disk pointing at the observer. By convention, we choose the $y$-direction to correspond to these spin axes.

The spatial and density scales of the images are irrelevant in this work as long as the flux is low enough for the gas to be optically thin; following \citet{M87PaperV}, the simulations have $M=6.5 \times 10^9\,M_\odot$ and $D=16.8$ Mpc. We do not know details of the magnetic flux or the electron temperature, so we survey over the typical MAD/SANE models and $R_\text{high}=1,10,40,160$. For each of these, the mass scale unit is chosen such that the total flux is approximately $0.5$ Jy. One of these simulations is split into elevation regions and only emission from that region is considered, resulting in a movie for each elevation slice. A full set of fluid parameters are given in \autoref{tab:corr:fluidsim} and corresponding image parameters in \autoref{tab:corr:imagesim}. We also use a separate simulation to test the effects of the fastlight approximation and to test the effects of cadence.

\autoref{fig:corr:movie} shows representative images of two example simulations. GRMHD images of M87* show an average image of a bright ring and diffuse emission, dominated by gravitational lensing effects in the optically-thin regime. On top of this, we see spiral features that rotate in the same direction as the accretion flow and are roughly centered at the black hole. The total brightness, asymmetry, and other large-scale image modes also vary in the simulations. We make an inherent assumption that fluctuations of the large-scale modes are caused by boundary conditions, i.e., by the variability of the infalling material at large radii. The small-scale spiraling features are likely emerging from the saturated state of the turbulence. These fluctuations depend on details of the fluid, so we now measure their correlation timescales and rotation rates to classify them. 

\section{Image-Averaged Correlations}\label{sec:corr:methodology}

We wish to measure the correlations of the fluctuations present in the GRMHD movies. Finding them is challenging since the simulations have a red-noise power spectrum with the largest fluctuations occurring on the longest timescales \citep{Georgiev2022}, and the finite simulations do not necessarily probe sufficiently long timescales. We attempt to mitigate this in two ways: by lightcurve-normalizing and by mean-subtracting on a fixed timescale. We also explore here the effects of smoothing the images as an approximation of the limited resolution of the EHT.

We define an image-integrated correlation of two images $A(x,y,t)$ and $B(x,y,t)$ in a standard way and incorporate a method to focus on single timescales. That is,
\begin{equation}
    \mathcal{C}=\frac{\iint (A-\langle A\rangle)(B-\langle B\rangle)dx dy}{\sqrt{\left[ \iint(A-\langle A \rangle)^2 dx dy\right]\left[ \iint(B-\langle B\rangle)^2 dx dy\right]}}\label{eq:corr:correlation},
\end{equation}
where the integral over $x,y$ is approximated with a sum over pixels, and the angled brackets represent some temporal average. We can get a measure of the simulation correlation by averaging the correlation over all sets of images ($A$, $B$) either a time $\Delta t$ or angle $\Delta \phi$ apart. We denote this $\langle\mathcal{C}\rangle (\Delta t, \Delta \phi)$, and by definition, $\langle\mathcal{C}\rangle (0,0)=1$. Practically, we first find the center of the bright ring of emission in the average image and then use \texttt{SciPy} \citep{SciPy} to rotate about this center. \autoref{sec:corr:centering} shows the centering procedure in detail.

Note that $\langle\mathcal{C}\rangle$ is not straighforwardly measurable from independent EHT images as the lack of an absolute complex phase in the Fourier data makes each observation independently shifted, scrambling the concept of an average image. This problem goes away in the presence of a stationary feature, e.g., a bright ring of emission. Instrument improvements, such as frequency phase transfer, can ameliorate the inability of the EHT to measure absolute position. We leave the exact resolution of this issue and application to/validation with EHT data to future work.

\subsection{Lightcurve-Normalization}

\begin{figure}
    \centering
    \includegraphics[width=\columnwidth]{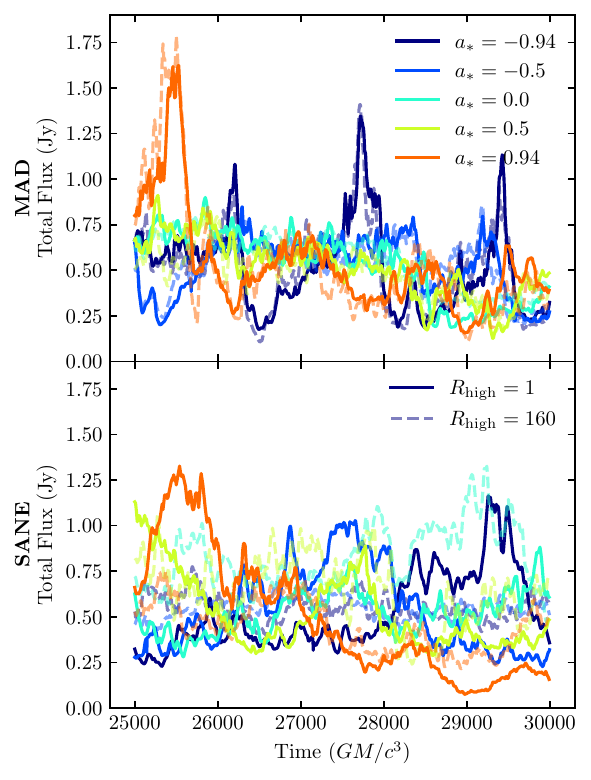}
    \caption{Total flux lightcurves for a sample of the simulations used. The top panel contains MAD models for all spin values, and the bottom panel contains the same for SANE simulations, with only $R_\text{high}=1$ (solid) and $R_\text{high}=160$ (dashed) shown. The short timescale variability is roughly stochastic, but there are long-timescale trends, such as a decaying flux in the SANE, $a_*=0.94$ model.}
    \label{fig:corr:lc}
\end{figure}

One mitigation strategy for the long-timescale effects is to assume that they are dominated by a fluctuation in the total flux lightcurve, motivated by the findings in \citet{Georgiev2022} that the largest variability is on the largest spatial scales. \autoref{fig:corr:lc} shows the total flux lightcurves for a representative subset of the models used. The total flux of frames can vary by up to an order of magnitude during the $5,000\, GM/c^3$ time window shown. The existence of these long-timescale trends suggests that the simulations have not been run long enough to reach a steady state. The mass within the simulation, initially organized as a hydrodynamically-stable torus, also drains, causing the mass accretion rate (related to the total flux) to drop on timescales of about $15,000\, GM/c^3$. This is particularly evident in the SANE, $R_\text{high}=1$ simulation. To counteract this effect, we normalize each frame to have a unit total flux, that is 
\begin{equation}
    \mathcal{I}(x,y,t)=\frac{I(x,y,t)}{L(t)}=\frac{I(x,y,t)}{\iint I(x,y,t) dx dy}.
\end{equation}
Where the optical depth is large, this is equivalent to changing the mass scale of the simulations. However, near the photon ring, the longer photon path decreases the optical depth, and this could lead to artifacts in the correlations.

\subsection{Mean-Subtraction}

The second mitigation strategy is to impose a temporal filter on the calculation of the mean. Given an image, $I(x,y,t)$, we define a Gaussian-weighed mean, so that images separated by long times correspond to a correlation of $0$, and we are not affected by the finite simulation length. Similarly to \citet{Georgiev2022}, we define a moving mean as
\begin{equation}
    \langle I\rangle_T(x,y,t)=\int I(x,y,t')\frac{1}{\sqrt{2\pi} T}\exp\left[-\frac{(t-t')^2}{2 T^2}\right]dt.
\end{equation}
Numerically, this integral becomes a sum over frames, and the normalization is over all included frames. Practically, we need only choose a $T$ longer than any correlation timescale of the small-scale spiral fluctuations, but small enough to get many independent samples in a simulation length. 

\subsection{Smoothing}
In order to approximate the effects of the EHT beam size, we convolve the images with a circular gaussian with a standard deviation of $10\,\mu$as, or a FWHM of $\sim 23.6\,\mu$as. Practically, this is done with the multidimensional gaussian filter in $\texttt{SciPy}$ \citep{SciPy}.

\section{Application to One Simulation}\label{sec:corr:1sim}

We now apply the procedures of the previous section and interpret the generic features that simulations produce. We also test the effects of smoothing, lightcurve-normalization, and averaging timescale. In particular, we are interested in the coherent fluctuations which manifest as spiral arms instead of the more prominent total flux and brightness asymmetry variations that are expected from changes in the mass accretion rate far away from the black hole.

\subsection{Long-Timescale Variability}
\begin{figure*}[t]
    \centering
    \includegraphics[width=\textwidth]{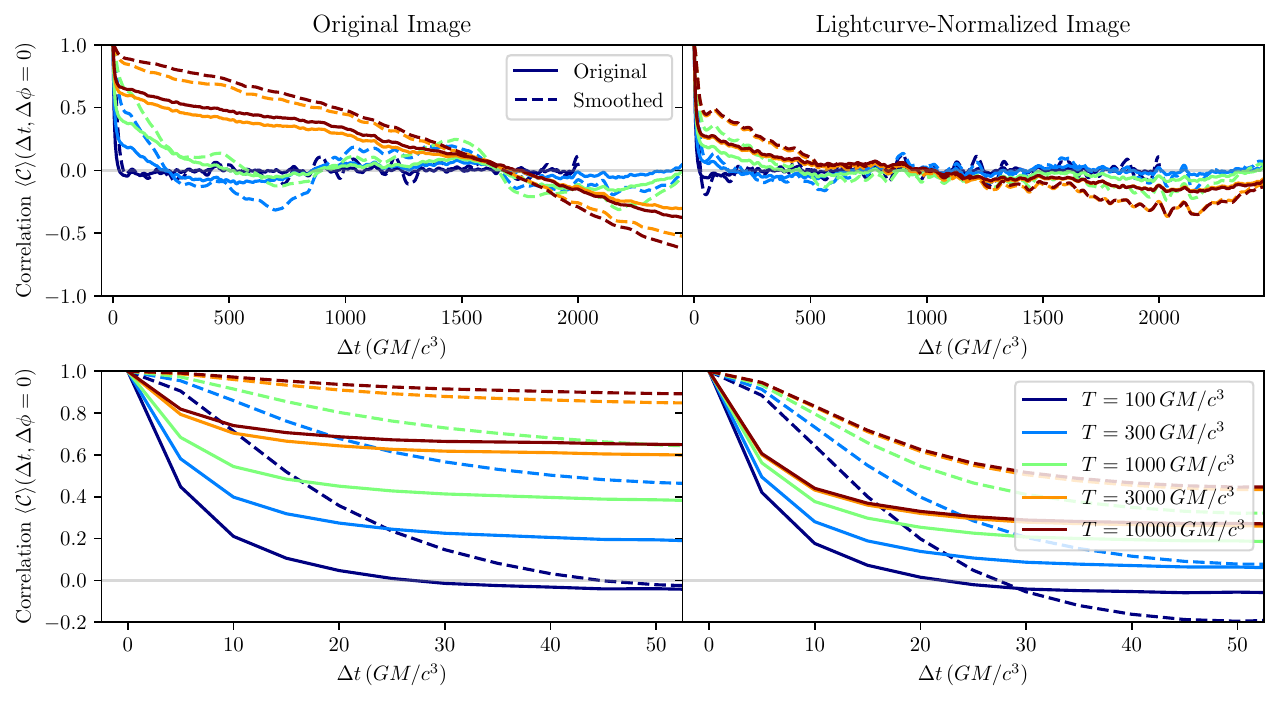}
    \caption{Dependence of the correlation on mean-subtraction, lightcurve-normalization, and smoothing for a simulation with the strongest long-timescale trends. Different colors show mean-subtraction on different timescales. Solid lines show the unsmoothed image, and dashed lines show the image smoothed with a gaussian with a standard deviation of $10\,\mu$as. The left panels are the original images, while the right panels use the images after lightcurve normalization. The bottom panels contain the same lines as the top but zoomed in to highlight the short-timescale behaviors.}
    \label{fig:corr:corr_T_smooth}
\end{figure*}

\autoref{fig:corr:corr_T_smooth} shows the effects of smoothing the images, lightcurve-normalization, and the mean image subtraction procedure. The correlation shown involves no rotation and is thus independent of a center choice. We specifically choose a simulation with one of the strongest long-timescale trends to explore effective mitigation strategies (SANE, with $a_*=0.94$ and $R_\text{high}=1$). With no mitigation, corresponding to the red curve with $T=10,000\, GM/c^3$, there is a hint of two separate timescales: the correlation decays with a timescale of $30\,GM/c^3$ before plateauing and then slowly decays with a timescale of more than $1,000\,GM/c^3$. It is unclear whether this long timescale is physically important or a numerical artifact of either finite simulation length or a draining of the torus. 

Applying lightcurve-normalization has a massive effect. Since \autoref{eq:corr:correlation} is independent under a scaling factor, the lightcurve-normalization procedure only affects the weighting of each image in the average. If the long-timescale effects are limited to a scaling of the mass accretion rate and the gas were optically thin everywhere, this procedure would remove the effects relating to a draining torus. The correlation function is certainly reduced; however, there is still a residual effect. For large $T$, there still appear to be two correlation timescales. This may be related to the optical depth of the photon ring, and the rescaling has not equally reduced the long timescale correlation in the bright ring structure.

The mean subtraction procedure is equivalent to a filter applied to a power spectrum, and as we take mean images on shorter timescales, all correlations at long $\Delta t$ are explicitly suppressed. For this simulation, as we suppress the long-timescale behavior, the measured correlation timescale is entirely determined by the choice of $T$. If applied to EHT data, this timescale would be set by the time over which observations were taken, noting that we can always subdivide data to measure averages on smaller timescales.

For the rest of this section, we use a combination of lightcurve-normalization and an averaging timescale to focus on the short-timescale effects. We take $T=100\,GM/c^3$ and do not consider timescales longer than this. EHT reconstructions will inherently smooth flux on scales smaller than a beam, and smoothing images has a net effect of lengthening correlation timescales. Furthermore, we do not include smoothing as a parameter and leave its study to future work when it is applied to specific EHT data.

\subsection{Rotation}

\begin{figure*}[t]
    \centering
    \includegraphics[width=\textwidth]{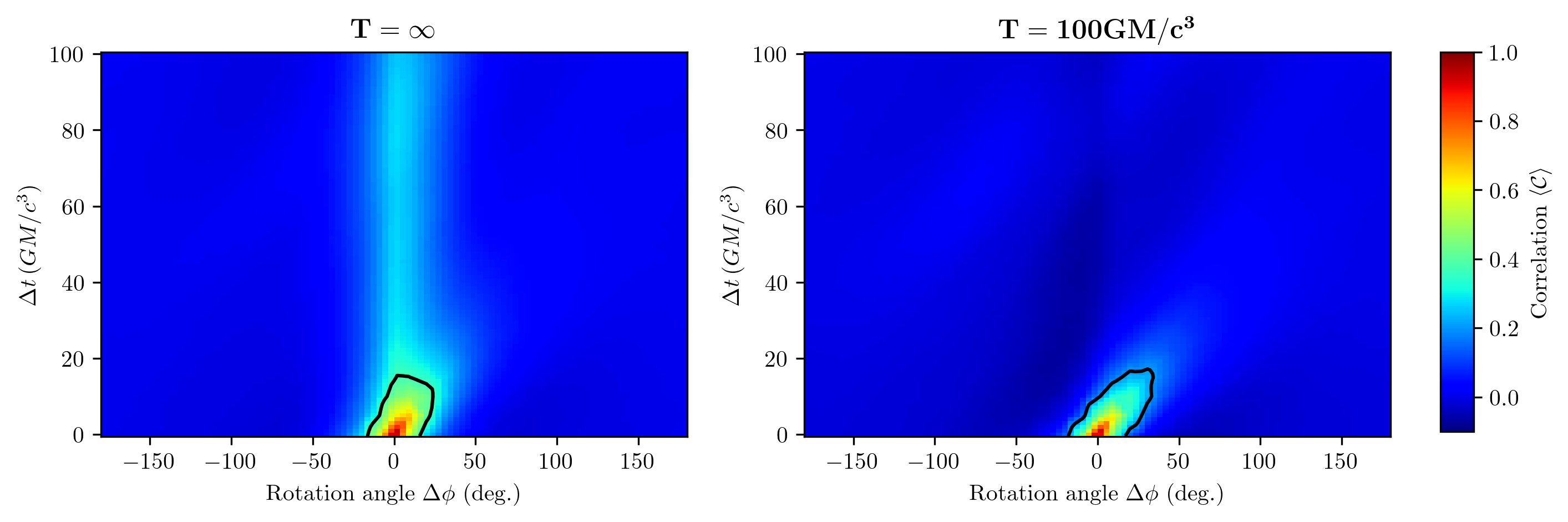}
    \caption{Correlation as a function of time and angle. The left panel shows an infinite averaging time, while the right has $T=100\, GM/c^3$, thus suppressing long-timescale correlations. As a result, while the left black contour is $\langle\mathcal{C}\rangle=1/e$, the matching right contour is about $\langle\mathcal{C}\rangle=0.2$. The correlation maps have been interpolated from the original $5\,GM/c^3$ temporal spacing for visual clarity and for smoother contours.}
    \label{fig:corr:example_rotation}
\end{figure*}

\autoref{fig:corr:example_rotation} shows a simulation's correlation map as a function of both time and rotation. The left panel shows the correlation when only lightcurve-normalization is used to mitigate the long-timescale effects. For $|\Delta \phi|\lesssim 15^\circ$, the correlation timescale extends longer than any other structure and is distinct from the structure at small $\Delta t$. In order to separate this, we perform the mean subtraction procedure, thus entirely removing the long-timescale correlations. The shape of the short-timescale correlation is preserved; however the correlation value is suppressed everywhere, so we measure the timescale at $\langle\mathcal{C}\rangle=0.2$. The timescale of the mean-subtracted correlation roughly matches an $e$-folding time of the correlation without mean-subtraction. Hereafter, we fix $T=100~GM/c^3$.

Immediately apparent in \autoref{fig:corr:example_rotation} is that the correlation has a preferred direction, about 1 degree per $GM/c^3$. This rotation is expected, as the GRMHD movies look like rotating spirals, and is precisely the effect we wish to measure. To better measure these rotations, we first calculate the contour of $\langle\mathcal{C}\rangle=0.2$ from an interpolated two-dimensional measurement. Then, we define the maximum correlation timescale as the maximum timescale along the contour. Lastly, we define the rotation rate as $\Delta \phi/\Delta t$ to this location. We also define a rough uncertainty in the rotation rate as the collection of rotation rates that have a correlation timescale of $95$-$100$\% of the maximum timescale. The primary source of uncertainty in this procedure is the low cadence of the frames. In practice, this uncertainty will be set by the ability to reconstruct images from EHT data.

\section{Application to Many Simulations}\label{sec:corr:manysims}

\begin{figure*}
    \centering
    \includegraphics[width=\textwidth]{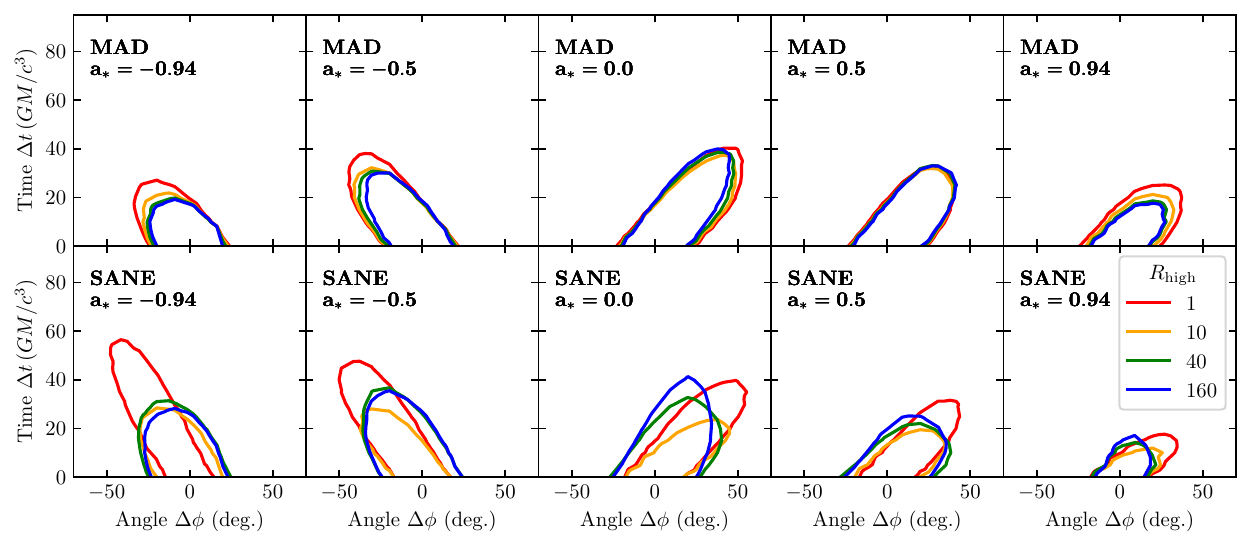}
    \caption{Contours of constant correlation $\langle \mathcal{C}\rangle=0.2$ for different accretion flow types. The specifics are identical to those used for the simulation in \autoref{fig:corr:example_rotation}. The rotation of features is aligned with the direction of the large-scale accretion disk, even for retrograde models.}
    \label{fig:corr:contours}
\end{figure*}

\begin{figure*}
    \centering
    \includegraphics[width=\textwidth]{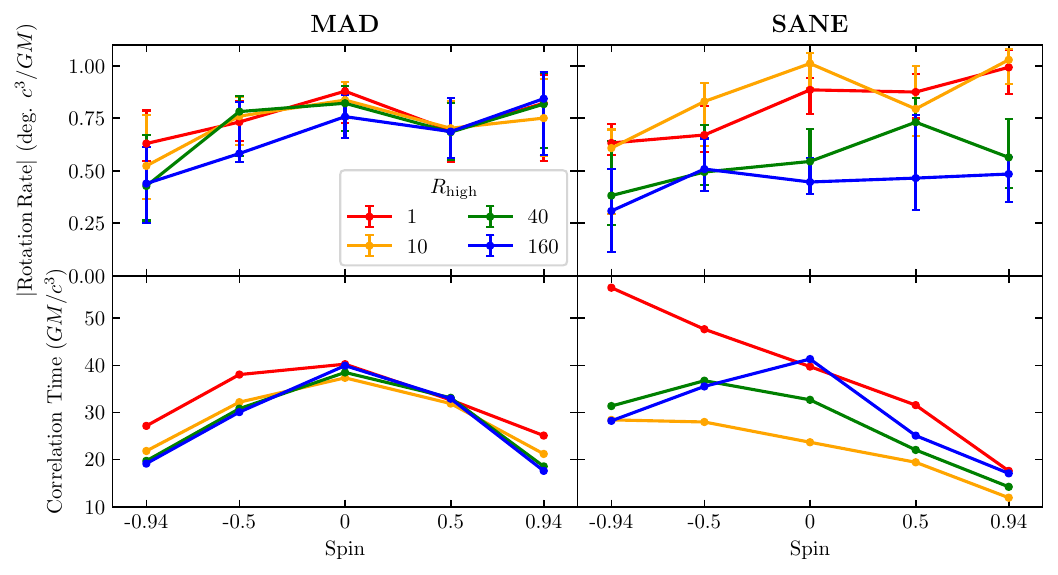}
    \caption{Synthesis of the rotation rate and maximum correlation timescale for the simulations in \autoref{fig:corr:contours}. The rotation rates for $a_*<0$ have been flipped to better show the trend with spin.}
    \label{fig:corr:rotrates}
\end{figure*}

\autoref{fig:corr:contours} shows the contours of $\langle\mathcal{C}\rangle=0.2$ for all the simulations in model set A covering the two accretion states (MAD/SANE), 5 spin values, and 4 $R_\text{high}$ values. Most simulations appear to have a preferred rotation rate, and a correlation timescale of about $30\,GM/c^2$. The flip in rotation rate is caused by the flip in inclinations for $a_*<0$, such that the observed rotation is always in the direction of the large-scale disk. From these contours, we measure the correlation timescales and the rotation rates and their associated uncertainties, which are summarized in \autoref{fig:corr:rotrates}.

MAD and SANE accretion flows behave differently. All MAD models give the nearly constant rotation rate of about $\pm0.8$ degrees per $GM/c^3$, independent of $R_\text{high}$. Since the MAD models are dominated by streams of irregular accretion near the midplane, the emission tends not to depend on the specifics of the electron temperatures \citep{M87PaperV,PATOKA}. There is a weak dependence of the rotation rate on the spin, possibly due to a slower azimuthal velocity at retrograde spin. The correlation timescale inversely depends on the magnitude of the spin. Since the black hole event horizon is smaller for larger spin magnitudes, this could originate from an emission region at smaller radii where timescales are shorter.

SANE models are split into three groups. For $R_\text{high}=1$, the emission comes from the midplane and can extend significantly further out than the photon ring, particularly for retrograde spin. This is seen in the correlation timescales, which seem to be related to the typical radius of emission and decrease with $a_*$. For $R_\text{high}=10$, the emission is still dominated by the midplane, but now a significant portion of the emission originates closer to the black hole. This gas is evolving faster, thus the correlation timescale decreases. The emission at higher values of $R_\text{high}$ originates from regions closer to the jet. These results indicate that the gas features in the corona/jet region that are responsible for the main image emission rotate slower than features in the midplane. Overall, the correlation timescale seems to be primarily a probe of the size of the emission region.

\subsection{Origin of the Rotation Rate}
\begin{figure}
    \centering
    \includegraphics[width=\columnwidth]{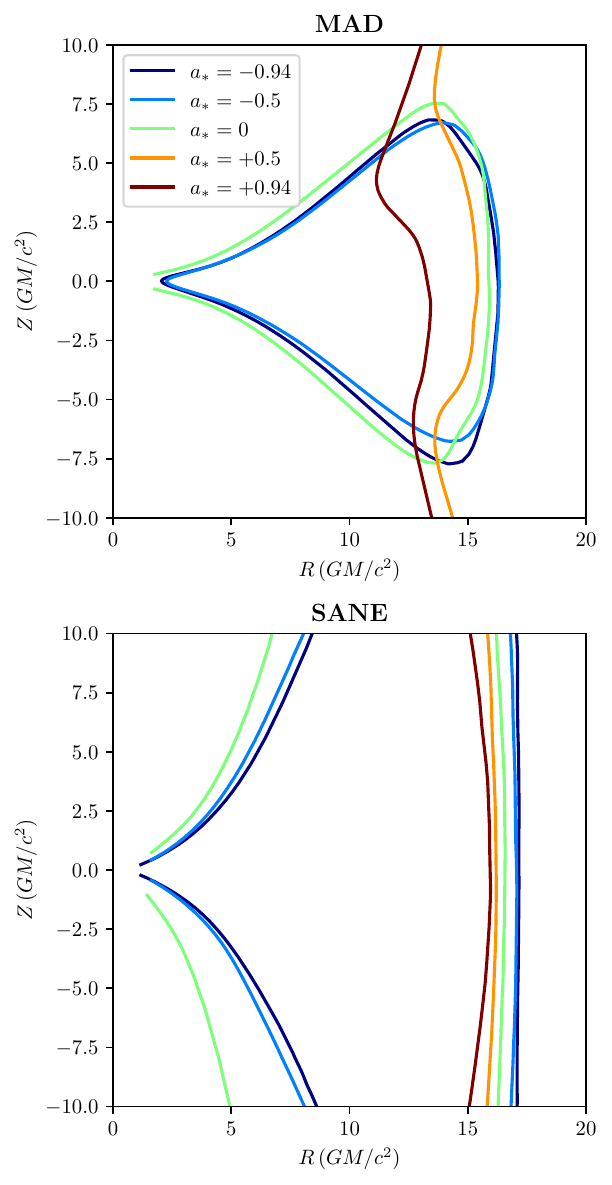}
    \caption{Contours of $u^\phi/u^t=0.8^\circ /(GM/c^3)$ for the simulations used. In the midplane, this rotation rate occurs at a radius of about $15\,GM/c^2$, far away from the emission region. Retrograde and zero spin models can reach this rate close to the black hole but above the midplane.}
    \label{fig:corr:omega}
\end{figure} 

Most GRMHD simulations predict a rotation rate of about $0.8^\circ$ per $GM/c^3$. A natural assumption is that the spiral features rotating in the image are caused by spiral features in the accretion flow rotating at the same angular velocity, $\Omega=u^\phi/u^t\approx 0.8^\circ\,c^3/GM$. In the midplane, the SANE GRMHD simulations are roughly Keplerian, with
\begin{equation}
    \Omega\approx\Omega_K=\frac{GM}{r^{3/2}-a_*}.
\end{equation}
Equating these, the rotation rate in the images would need to come from $r\approx 17\,GM/c^2$, well outside of the emission region. Taking a more rigorous approach with the simulation's average fluid velocity, \autoref{fig:corr:omega} shows the contours of this rotation rate, that is, a map of where emission would need to come from so that the rotation rate in the images matches the rotational fluid velocity. For $a_*=0.5$ and $a_*=0.94$, this only happens far away from the black hole. For zero and retrograde spin, however, it is possible for the emission to originate from slightly above the midplane and thus match the image rotation rate with $\Omega$.

In this section, we argue that the rotational rates observed in GRMHD movies correspond to features moving in the accretion flow at a different speed than the fluid velocity, akin to a backward traveling spiral wave. First, we rule out a lensing effect, by testing the effects of the fastlight approximation and by a rotating hot spot. Then, we study the effects of including emission only from a particular latitude to show that each latitude contributes to the total correlation map with the same rotation rate.

\subsubsection{Slowlight vs Fastlight}
\label{sec:slowlight}

\begin{figure*}
    \centering
    \includegraphics[width=\textwidth]{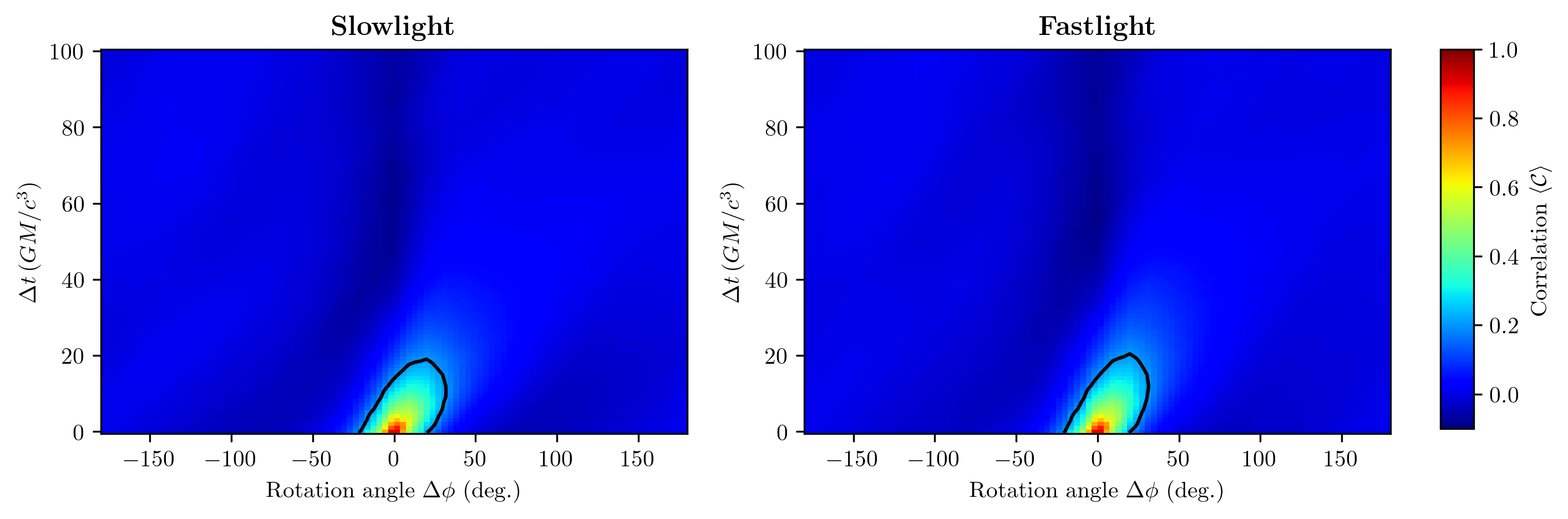}
    \caption{Correlation as a function of time and angle for the same simulation imaged with (right) and without (left) the fastlight approximation. The contours correspond to $\langle\mathcal{C}\rangle=0.2$ after interpolating in the same way as in \autoref{fig:corr:example_rotation}. The two simulations produce similar results.}
    \label{fig:corr:slowfast}
\end{figure*}

All of the images so far have used the fastlight approximation, in which the accretion flow is assumed to be constant during the imaging process. However, the velocity of the gas is comparable to the speed of light near the black hole, and it is possible this affects an observed rotation rate. To test the effects of this fastlight approximation, we use model sets B and $\text{B}_s$, composed of the same fluid simulation, but imaged with and without the fastlight approximation, respectively. We first align the two simulations' time windows by maximizing the cross-correlation of their total flux lightcurves with respect to a time offset. After this, the lightcurves are very similar, and both simulations have the same time cadence and window length. Imaging is done with dumps spaced $0.5\,GM/c^3$, but only every sixth frame (i.e., a cadence of $3\,GM/c^3$) is used for the correlation analysis.

\autoref{fig:corr:slowfast} shows the time and azimuthal correlation of the two simulations. The correlation is a measure averaged over many images, and although individual snapshots of the two simulations are visually distinct, $\langle \mathcal{C}\rangle$ appears similar. Quantitatively, a typical correlation measurement of the two simulations differs by $5-10\%$, slightly above the statistical noise from using $\sim 1000$ images. Certainly, there is not enough of a difference to explain the image features rotating slower than the gas rotation.

\subsubsection{Hotspot}\label{sec:corr:hotspot}

\begin{figure*}
    \centering
    \includegraphics[width=\textwidth]{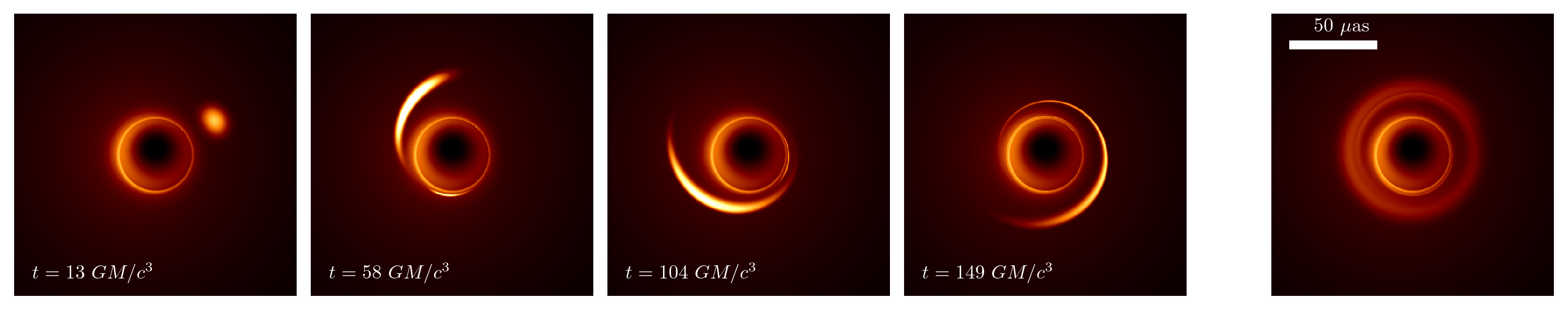}
    \includegraphics[width=0.5\textwidth]{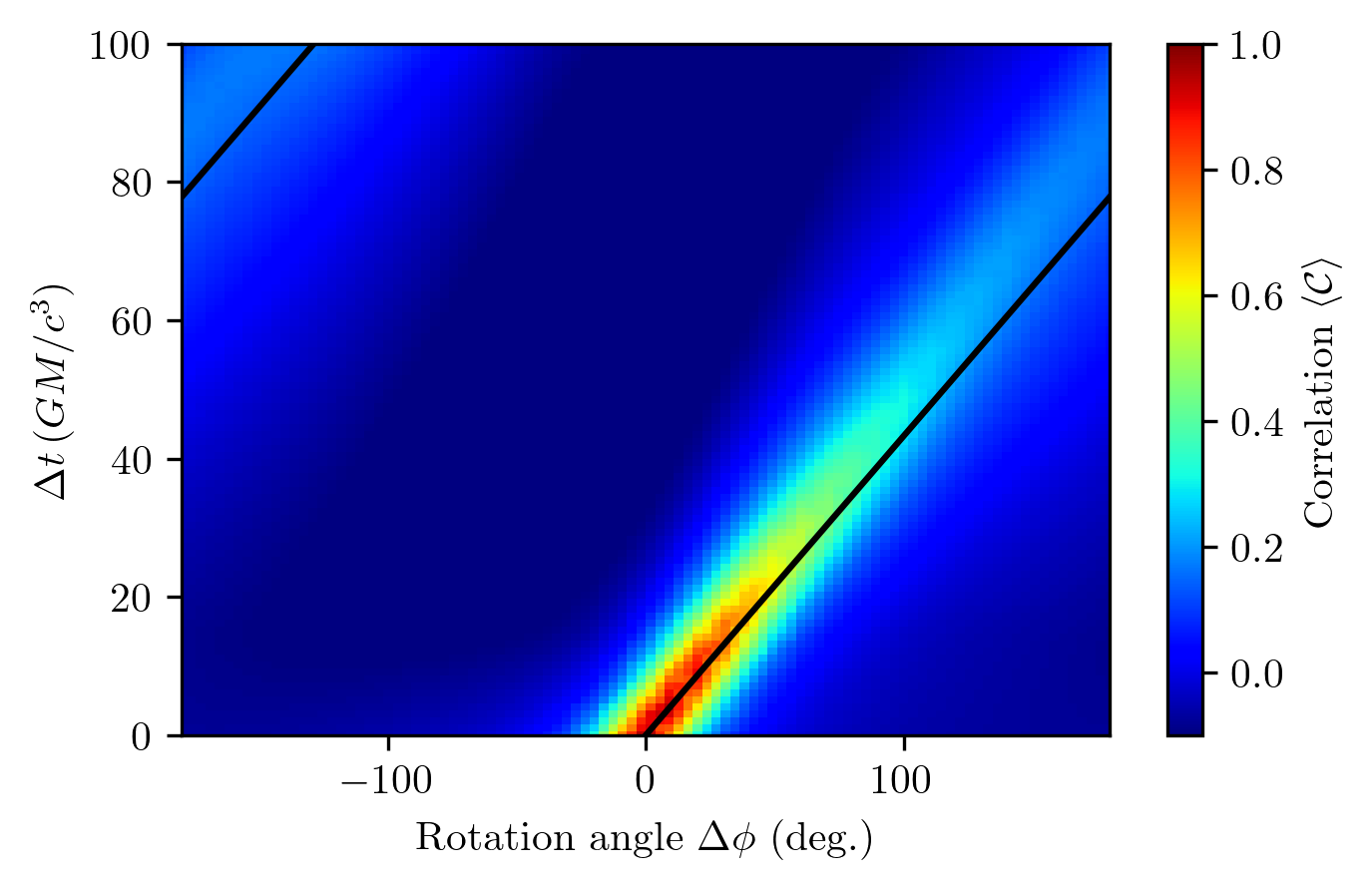}
    \caption{Example frames and correlation map of an orbiting hotspot model. The top panels show four sequential frames (left) and the average image (right). The bottom panel shows the same quantity as in \autoref{fig:corr:example_rotation}. The solid black line is the fluid rotational rate of the Keplerian spot at a radius of $8.5\, GM/c^2$, and matches the observed rotation in the images.}
    \label{fig:corr:hotspot}
\end{figure*}

An image of a black hole accretion flow mixes the emission from many locations of gas, so it is possible that a feature moving in the accretion flow may not appear to move the same way after being lensed. For this test, we use the RIAF+hotspot model in \citet{Tiede2020}.

The constant RIAF background is from \citet{Broderick2016} with the parameters slightly changed to match the total flux of M87*, and thus the approximate amount of optical depth. On top of this diffuse background, there is an overdensity of electrons placed in the midplane at $r=8.5\,GM/c^2$. The center of this spot has 
\begin{equation}
    u^r=u^r_K+\alpha (u^r_\text{ff}-u^r_K)
\end{equation}
and 
\begin{equation}
    \Omega=\Omega_K+(1-\kappa) (\Omega_\text{ff}-\Omega_K)
\end{equation}
where the $K$ subscript refers to Keplerian motion, and the $\text{ff}$ subscript refers to freefall. For this spot, we set $\kappa=1$ and $\alpha=0.005$, so that the spot has a fixed rotation rate as it falls into the black hole. Since the spot has a finite size, it shears and diffuses and does not keep its original shape. The model is imaged at an inclination of $18.2^\circ$ using slowlight.

\autoref{fig:corr:hotspot} shows images of this hotspot model and the correlation map. Also shown is the rotation rate of the spot at its initial location of $r=8.5\,GM/c^2$. There is a prominent rotation rate that matches the Keplerian rate, and thus the approximate rotation of the spot in space. Thus, we conclude that for a face-on black hole such as M87*, an orbiting feature in the gas creates a similarly orbiting feature in the images with the same rotation rate.

\subsubsection{Elevation}\label{sec:corr:elevation}

The contours of $u^\phi/u^t$ in \autoref{fig:corr:omega} suggest that, for zero or retrograde spin, a slow rotation rate could be present in the gas close to the black hole, but above the midplane. 

To test this, we decompose images of a simulation into elevation slices labeled as model set A${}_e$. Each image of each slice corresponds to emission only taken in some range of elevation $z$. From the image sets of each slice, we independently measure the correlations, although they are all centered on the same position. The simulation used is MAD, with $R_\text{high}=40$ and $a_*=-0.5$ and imaged at an inclination of $17^\circ$. The spacings in $z$ are every $0.5\,GM/c^3$ from $-9.5\,GM/c^3$ to $9.5\,GM/c^3$,
and we take 1000 images from the time window $25,000$-$30,000\,GM/c^2$. With this inclination, positive $z$ corresponds to emission coming from nearer to the observer than negative $z$.

\begin{figure*}
    \centering
    \includegraphics[width=\textwidth]{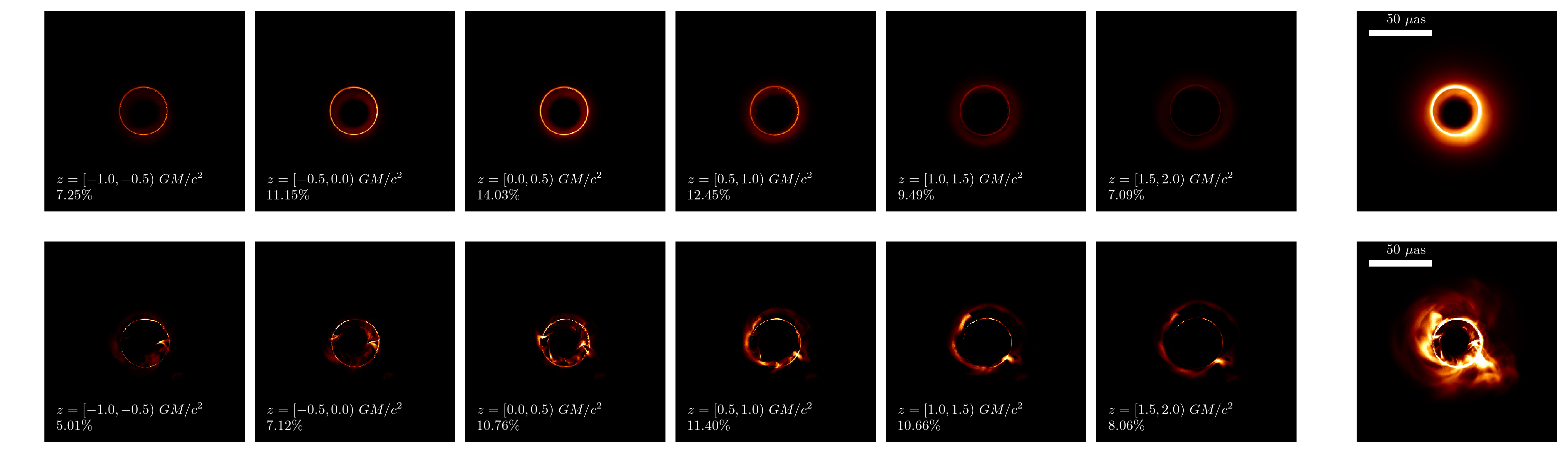}
    \includegraphics[width=0.7\textwidth]{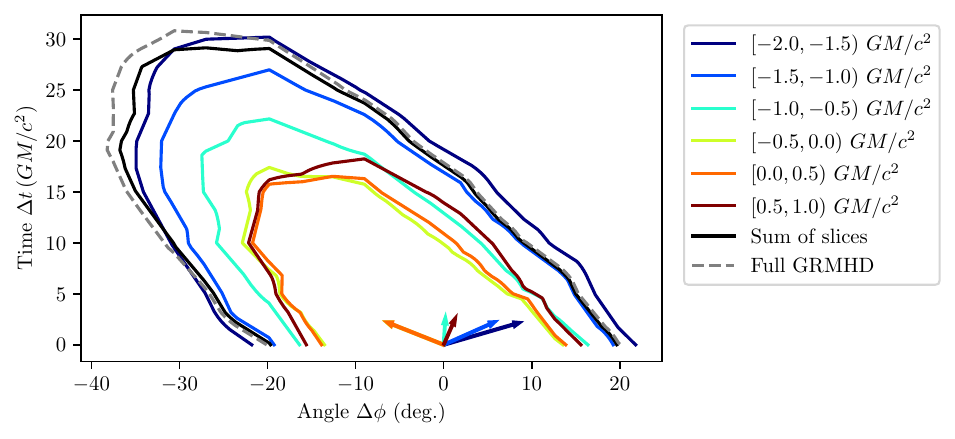}
    \caption{Example frames and correlation contours of a simulation sliced along elevation. The top row of panels shows the time-averaged images for each slice (left) and the sum over slices (right). The second row of panels shows a single image at $5,000\,GM/c^2$ from each slice (left) and the combined image (right). The percentages measure the contributions of a slice to the total image flux. The bottom plot shows the contours of correlation for each slice, the sum over the slices, and the simulation including all gas in the imaging process. The arrows near (0, 0) show the average $\Omega$ of the gas in the corresponding slice at $r=4\,GM/c^2$.}
    \label{fig:corr:elevation}
\end{figure*}

\autoref{fig:corr:elevation} shows example images and the correlation contours in the same style as \autoref{sec:corr:manysims} for the slices near the midplane. The bulk of the emission comes from near the midplane as that is where the gas density is highest. The images constructed as a sum of elevation slices are similar to the images created using all the gas, implying that optical depth effects are minor. The correlation contours similarly match between the two simulations (solid black and grey dashed lines).

The different elevation slices have roughly the same rotation rate, at least for the dominating emission near the midplane. The correlation timescale increases with the elevation away from the observer. However, the relative contribution to the emission decreases, so the correlation of the full simulation is some combination of bright midplane emission, and prominently correlated emission away from the midplane. Each elevation slice contributes with the same rotation rate.

\autoref{fig:corr:elevation} also shows the average fluid rotational velocity at $r=4\,GM/c^3$ as rays emanating from $(\Delta t,\Delta \phi)=(0,0)$. These do not equal the rotation seen in the images and are sometimes in the opposite direction. To make them match, the emitting radius would need to be further out for higher elevations. For $z=2\,GM/c^3$ above the midplane, the gas rotates in the same direction as the black hole (opposite the rotation seen in images) all the way to $r\sim 7\,GM/c^2$. Therefore, it is unlikely that the coherent fluctuations are so far away from the black hole and rotate with the average fluid velocity. Although in these simulations, the jet co-rotates with the black hole and the disk with the large-scale angular momentum, we find that the features are only affected by the disk rotation sense \citep{Wong2021,Conroy_2026}. 

It is noteworthy that the fluid velocity at a point in the MAD simulations varies significantly, up to $100\%$ for retrograde spins, and so it is possible that the rotating features only appear when the value of $\Omega$ briefly lowers in magnitude. It is also possible that the features are not moving gas, but rather a spiral wave backward-propagating with about half the fluid velocity and a vertical structure such that there is not much change in correlation rotation rate with elevation. We leave an exact connection for future work and note that the vertical structure of the fluid velocity is insufficient to explain the discrepancy between the average fluid velocity and the observed correlation rotation rate.

\section{Conclusions}
\label{sec:conclusion}

In this work, we study the variability present in simulated images of \m87, focusing on the coherently rotating spiral features. We first separate out the variability associated with the mass accretion rate or with long-timescale trends not sufficiently captured by the simulations by mean-subtracting and lightcurve-normalizing. We show that these effects are distinguishable from the variability on event-horizon scales. We then construct image-averaged correlation maps for a library of simulations spanning black hole spin, MAD and SANE accretion flows, and electron thermodynamics. These measure the similarity of images a time and angle apart. From each of these, we are able to measure their rotation rate and correlation timescale.

The simulations show a clear rotation rate in their correlation maps in the same direction as the large-scale accretion flow, as well as a unique correlation timescale. MAD models have nearly the same rotation rate of ${\sim 0.8^\circ c^3/GM}$ regardless of spin or $R_\text{high}$, and their correlation timescale peaks for zero spin. SANE models have more variance in the rotation rate depending on the location of the flow parameters, though still averaging to the same rotation rate as the MAD models. These rotation rates are consistent with previous measurements \citep{Conroy_2023}. The correlation timescales are $10$-$50\, GM/c^3$, and their dependence on model type can be explained as a measure of the dynamical timescale in the emission region. Importantly, this short correlation timescale validates assumptions about the independence of snapshots in EHT analyses that have used one simulation to generate a population of turbulent realizations \citep{M87PaperV,M87PaperVI,M872018Theory}. Observationally, this implies that measurements of coherent features in M87* with the EHT require probing timescales of at least $10\, GM/c^3\approx 3$ days, and many such realizations for a statistical characterization.

The typical rotation rate we measure in the GRMHD images is about half the amount expected from the fluid velocity. We argue that the spiral features in the images correspond to similar features in the accretion flow, yet move at a different speed than the fluid velocity (e.g., a backward-traveling wave). To build confidence in this assertion, we use a toy model composed of a static accretion flow and a shearing orbiting hot spot. The resultant correlation maps clearly show a rotation rate that matches the velocity of the orbiting spot. We also test the effects of the fastlight approximation, confirming that there are no spurious lensing effects altering rotation rate measurements. Furthermore, when decomposing the emission into latitudinal slices, we find that emission coming from every part of the simulation has the same rotation rate and is inconsistent with the average fluid velocity. This constancy in rotation rate persists when the location of the emission region as well as the direction and magnitude of the fluid velocity there varies significantly between simulations.

Applications of the results of the correlation analysis to M87* require a similar way to measure them from the data. Few observations are currently available, so any average image or correlation map will be subjected to a high amount of sampling noise. A key necessary test is to determine whether the correlation measure in the GRMHD images is altered after it has gone through the EHT image reconstruction process with the appropriate temporal coverage. The correlation we have looked at is image-averaged, and more information would exist in, e.g., an optical flow map that determines where in the image and in what direction fluctuations move. Furthermore, it may be possible to directly correlate along the tracks in the Fourier domain for which the EHT has data, though this increases the difficulty of interpreting motions. We leave these possible extensions for future work.

\begin{acknowledgments}
The authors acknowledge Abhishek Joshi, Vedant Dhruv, and Cora Prather for the construction of the Illinois \texttt{v3} GRMHD fluid and image library and for their assistance in utilizing it.

B.G. acknowledges partial support for this work from the Gordon and Betty Moore Foundation and NSF Grant No. 2535855. 

The Perimeter Institute for Theoretical Physics partially supported this work. Funding for research at the institute is provided by the Department of Innovation, Science and Economic Development Canada, and the Ministry of Economic Development, Job Creation and Trade of Ontario, both of which are branches of the Government of Canada.  Additionally, A.E.B. receives further financial support for this research through a Discovery Grant from the Natural Sciences and Engineering Research Council of Canada.

This work was supported by NSF grant AST 20-34306.
This research used resources of the Oak Ridge Leadership Computing Facility at the Oak
Ridge National Laboratory, which is supported by the Office of Science of the U.S.
Department of Energy under Contract No. DE-AC05-00OR22725.  This research used resources
of the Argonne Leadership Computing Facility, which is a DOE Office of Science User
Facility supported under Contract DE-AC02-06CH11357.  This research was done using
services provided by the OSG Consortium, which is supported by the National Science
Foundation awards \#2030508 and \#1836650.  This research is part of the Delta research
computing project, which is supported by the National Science Foundation (award OCI
2005572), and the State of Illinois. Delta is a joint effort of the University of Illinois
at Urbana-Champaign and its National Center for Supercomputing Applications.
\end{acknowledgments}

\software{\texttt{NumPy} \citep{numpy}, \texttt{SciPy} \citep{SciPy}
          }

\appendix

\section{Image Centering}\label{sec:corr:centering}

To calculate correlations between images at different angles, we need to choose a center, and there is no unique choice. Most GRMHD images show a bright ring corresponding to lensed emission, which is expected to be near the shadow edge. For a face-on black hole, this curve is a circle whose center\footnote{The GRMHD coordinates are centered at the black hole with the spin axis pointing vertically.} changes with spin,
\begin{equation}
    x_\text{center}=2a_* \sin 17^\circ \frac{G M}{D c^2}\approx 2.22 a_* \mu \rm{as}.\label{eq:corr:center}
\end{equation}
We instead find this center from the average image using the following procedure applicable to EHT images. First, we guess the center location and draw 36 rays emanating from this position at 10-degree intervals. For each, we find the radius to the maximum brightness location and find the standard deviation of these radii among the different rays. We choose the center of the image as the one that minimizes this standard deviation. This center is used for all frames of the simulation and is not found independently on the smoothed images or the lightcurve-normalized images. Note that applying this procedure to EHT data may not key in on the same feature, as our procedure requires a higher resolution to find a brightness peak. This will ultimately need to be validated on synthetic data.

\begin{figure*}
    \centering
    \includegraphics[width=\textwidth]{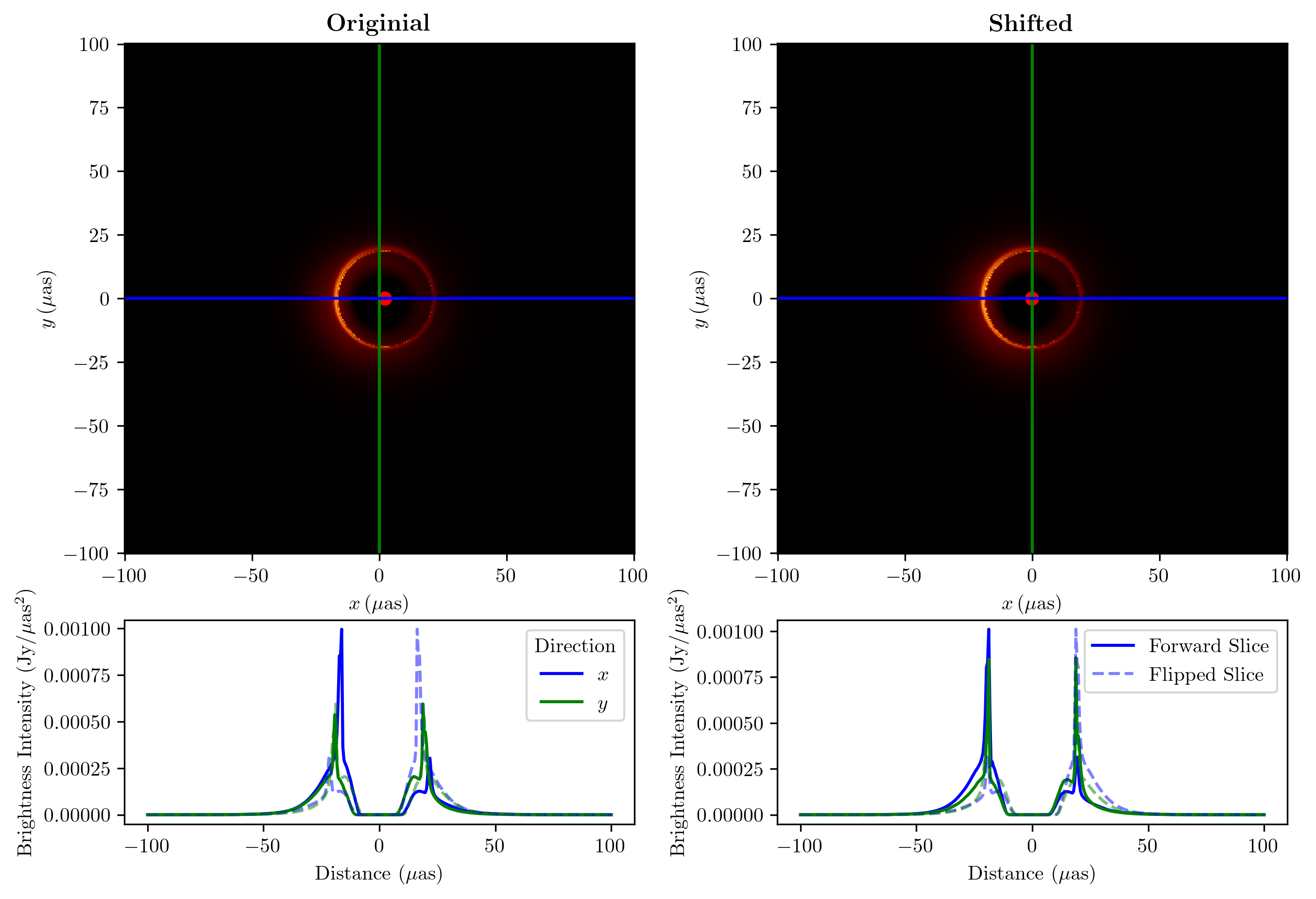}
    \caption{Demonstration of the centering procedure. The left column shows the raw GRMHD frame, while the right shows the frame after shifting. The top row contains the images, with the red dot representing the theoretical center of the photon ring given by \autoref{eq:corr:center}. The bottom row shows horizontal and vertical slices along the center of the images as solid lines, with dashed lines flipped along the respective axis for comparison purposes. Before centering, there is a clear offset in the bright ring structure, and after centering, the peaks all lie on top of each other.}
    \label{fig:corr:centering}
\end{figure*}

\autoref{fig:corr:centering} shows the images before and after shifting to the center of the bright ring. The simulation used is a MAD, with $a_*=0.94$, $R_\text{high}=1$, and an inclination of $163^\circ$, so it is maximally offset by gravitational effects. Before centering, the ring is offset, and the peaks along the cardinal directions do not align with a flip of the image. After measuring a center and shifting the images, the brightness peaks in all directions are better aligned. For the majority of simulations, this center agrees with the center of the shadow (red dot, \autoref{eq:corr:center}). This procedure will result in measuring rotations about the center of the bright ring, which does not necessarily match every rotating feature in the system.

\bibliography{references}{}

@ARTICLE{Hada2016,
       author = {{Hada}, Kazuhiro and {Kino}, Motoki and {Doi}, Akihiro and {Nagai}, Hiroshi and {Honma}, Mareki and {Akiyama}, Kazunori and {Tazaki}, Fumie and {Lico}, Rocco and {Giroletti}, Marcello and {Giovannini}, Gabriele and {Orienti}, Monica and {Hagiwara}, Yoshiaki},
        title = "{High-sensitivity 86 GHz (3.5 mm) VLBI Observations of M87: Deep Imaging of the Jet Base at a Resolution of 10 Schwarzschild Radii}",
      journal = {\apj},
         year = 2016,
        month = feb,
       volume = {817},
       number = {2},
          eid = {131},
        pages = {131},
          doi = {10.3847/0004-637X/817/2/131},
archivePrefix = {arXiv},
       eprint = {1512.03783},
 primaryClass = {astro-ph.HE},
       adsurl = {https://ui.adsabs.harvard.edu/abs/2016ApJ...817..131H}
}

@ARTICLE{BroderickLoeb_2006a,
       author = {{Broderick}, Avery E. and {Loeb}, Abraham},
        title = "{Imaging optically-thin hotspots near the black hole horizon of Sgr A* at radio and near-infrared wavelengths}",
      journal = {\mnras},
         year = 2006,
        month = apr,
       volume = {367},
       number = {3},
        pages = {905-916},
          doi = {10.1111/j.1365-2966.2006.10152.x},
archivePrefix = {arXiv},
       eprint = {astro-ph/0509237},
 primaryClass = {astro-ph},
       adsurl = {https://ui.adsabs.harvard.edu/abs/2006MNRAS.367..905B}
}

@ARTICLE{Tiede2020,
       author = {{Tiede}, Paul and {Pu}, Hung-Yi and {Broderick}, Avery E. and {Gold}, Roman and {Karami}, Mansour and {Preciado-L{\'o}pez}, Jorge A.},
        title = "{Spacetime Tomography Using the Event Horizon Telescope}",
      journal = {\apj},
         year = 2020,
        month = apr,
       volume = {892},
       number = {2},
          eid = {132},
        pages = {132},
          doi = {10.3847/1538-4357/ab744c},
archivePrefix = {arXiv},
       eprint = {2002.05735},
 primaryClass = {astro-ph.HE},
       adsurl = {https://ui.adsabs.harvard.edu/abs/2020ApJ...892..132T}
}

@ARTICLE{Jeter2020,
       author = {{Jeter}, Britton and {Broderick}, Avery E. and {Gold}, Roman},
        title = "{Differentiating disc and black hole-driven jets with EHT images of variability in M87}",
      journal = {\mnras},
         year = 2020,
        month = apr,
       volume = {493},
       number = {4},
        pages = {5606-5616},
          doi = {10.1093/mnras/staa679},
archivePrefix = {arXiv},
       eprint = {1804.05861},
 primaryClass = {astro-ph.HE},
       adsurl = {https://ui.adsabs.harvard.edu/abs/2020MNRAS.493.5606J}
}

@ARTICLE{Conroy_2023,
       author = {{Conroy}, Nicholas S. and {Baub{\"o}ck}, Michi and {Dhruv}, Vedant and {Lee}, Daeyoung and {Broderick}, Avery E. and {Chan}, Chi-kwan and {Georgiev}, Boris and {Joshi}, Abhishek V. and {Prather}, Ben and {Gammie}, Charles F.},
        title = "{Rotation in Event Horizon Telescope Movies}",
      journal = {\apj},
         year = 2023,
        month = jul,
       volume = {951},
       number = {1},
          eid = {46},
        pages = {46},
          doi = {10.3847/1538-4357/acd2c8},
archivePrefix = {arXiv},
       eprint = {2304.03826},
 primaryClass = {astro-ph.HE},
       adsurl = {https://ui.adsabs.harvard.edu/abs/2023ApJ...951...46C}
}

@ARTICLE{M87PaperI,
       author = {{Event Horizon Telescope Collaboration} and {Akiyama}, Kazunori and {Alberdi}, Antxon and {Alef}, Walter and {Asada}, Keiichi and {Azulay}, Rebecca and {Baczko}, Anne-Kathrin and {Ball}, David and {Balokovi{\'c}}, Mislav and {Barrett}, John and {Bintley}, Dan and {Blackburn}, Lindy and {Boland}, Wilfred and {Bouman}, Katherine L. and {Bower}, Geoffrey C. and {Bremer}, Michael and {Brinkerink}, Christiaan D. and {Brissenden}, Roger and {Britzen}, Silke and {Broderick}, Avery E. and {Broguiere}, Dominique and {Bronzwaer}, Thomas and {Byun}, Do-Young and {Carlstrom}, John E. and {Chael}, Andrew and {Chan}, Chi-kwan and {Chatterjee}, Shami and {Chatterjee}, Koushik and {Chen}, Ming-Tang and {Chen}, Yongjun and {Cho}, Ilje and {Christian}, Pierre and {Conway}, John E. and {Cordes}, James M. and {Crew}, Geoffrey B. and {Cui}, Yuzhu and {Davelaar}, Jordy and {De Laurentis}, Mariafelicia and {Deane}, Roger and {Dempsey}, Jessica and {Desvignes}, Gregory and {Dexter}, Jason and {Doeleman}, Sheperd S. and {Eatough}, Ralph P. and {Falcke}, Heino and {Fish}, Vincent L. and {Fomalont}, Ed and {Fraga-Encinas}, Raquel and {Freeman}, William T. and {Friberg}, Per and {Fromm}, Christian M. and {G{\'o}mez}, Jos{\'e} L. and {Galison}, Peter and {Gammie}, Charles F. and {Garc{\'\i}a}, Roberto and {Gentaz}, Olivier and {Georgiev}, Boris and {Goddi}, Ciriaco and {Gold}, Roman and {Gu}, Minfeng and {Gurwell}, Mark and {Hada}, Kazuhiro and {Hecht}, Michael H. and {Hesper}, Ronald and {Ho}, Luis C. and {Ho}, Paul and {Honma}, Mareki and {Huang}, Chih-Wei L. and {Huang}, Lei and {Hughes}, David H. and {Ikeda}, Shiro and {Inoue}, Makoto and {Issaoun}, Sara and {James}, David J. and {Jannuzi}, Buell T. and {Janssen}, Michael and {Jeter}, Britton and {Jiang}, Wu and {Johnson}, Michael D. and {Jorstad}, Svetlana and {Jung}, Taehyun and {Karami}, Mansour and {Karuppusamy}, Ramesh and {Kawashima}, Tomohisa and {Keating}, Garrett K. and {Kettenis}, Mark and {Kim}, Jae-Young and {Kim}, Junhan and {Kim}, Jongsoo and {Kino}, Motoki and {Koay}, Jun Yi and {Koch}, Patrick M. and {Koyama}, Shoko and {Kramer}, Michael and {Kramer}, Carsten and {Krichbaum}, Thomas P. and {Kuo}, Cheng-Yu and {Lauer}, Tod R. and {Lee}, Sang-Sung and {Li}, Yan-Rong and {Li}, Zhiyuan and {Lindqvist}, Michael and {Liu}, Kuo and {Liuzzo}, Elisabetta and {Lo}, Wen-Ping and {Lobanov}, Andrei P. and {Loinard}, Laurent and {Lonsdale}, Colin and {Lu}, Ru-Sen and {MacDonald}, Nicholas R. and {Mao}, Jirong and {Markoff}, Sera and {Marrone}, Daniel P. and {Marscher}, Alan P. and {Mart{\'\i}-Vidal}, Iv{\'a}n and {Matsushita}, Satoki and {Matthews}, Lynn D. and {Medeiros}, Lia and {Menten}, Karl M. and {Mizuno}, Yosuke and {Mizuno}, Izumi and {Moran}, James M. and {Moriyama}, Kotaro and {Moscibrodzka}, Monika and {M{\"u}ller}, Cornelia and {Nagai}, Hiroshi and {Nagar}, Neil M. and {Nakamura}, Masanori and {Narayan}, Ramesh and {Narayanan}, Gopal and {Natarajan}, Iniyan and {Neri}, Roberto and {Ni}, Chunchong and {Noutsos}, Aristeidis and {Okino}, Hiroki and {Olivares}, H{\'e}ctor and {Ortiz-Le{\'o}n}, Gisela N. and {Oyama}, Tomoaki and {{\"O}zel}, Feryal and {Palumbo}, Daniel C.~M. and {Patel}, Nimesh and {Pen}, Ue-Li and {Pesce}, Dominic W. and {Pi{\'e}tu}, Vincent and {Plambeck}, Richard and {PopStefanija}, Aleksandar and {Porth}, Oliver and {Prather}, Ben and {Preciado-L{\'o}pez}, Jorge A. and {Psaltis}, Dimitrios and {Pu}, Hung-Yi and {Ramakrishnan}, Venkatessh and {Rao}, Ramprasad and {Rawlings}, Mark G. and {Raymond}, Alexander W. and {Rezzolla}, Luciano and {Ripperda}, Bart and {Roelofs}, Freek and {Rogers}, Alan and {Ros}, Eduardo and {Rose}, Mel and {Roshanineshat}, Arash and {Rottmann}, Helge and {Roy}, Alan L. and {Ruszczyk}, Chet and {Ryan}, Benjamin R. and {Rygl}, Kazi L.~J. and {S{\'a}nchez}, Salvador and {S{\'a}nchez-Arguelles}, David and {Sasada}, Mahito and {Savolainen}, Tuomas and {Schloerb}, F. Peter and {Schuster}, Karl-Friedrich and {Shao}, Lijing and {Shen}, Zhiqiang and {Small}, Des and {Sohn}, Bong Won and {SooHoo}, Jason and {Tazaki}, Fumie and {Tiede}, Paul and {Tilanus}, Remo P.~J. and {Titus}, Michael and {Toma}, Kenji and {Torne}, Pablo and {Trent}, Tyler and {Trippe}, Sascha and {Tsuda}, Shuichiro and {van Bemmel}, Ilse and {van Langevelde}, Huib Jan and {van Rossum}, Daniel R. and {Wagner}, Jan and {Wardle}, John and {Weintroub}, Jonathan and {Wex}, Norbert and {Wharton}, Robert and {Wielgus}, Maciek and {Wong}, George N. and {Wu}, Qingwen and {Young}, Ken and {Young}, Andr{\'e} and {Younsi}, Ziri and {Yuan}, Feng and {Yuan}, Ye-Fei and {Zensus}, J. Anton and {Zhao}, Guangyao and {Zhao}, Shan-Shan and {Zhu}, Ziyan and {Algaba}, Juan-Carlos and {Allardi}, Alexander and {Amestica}, Rodrigo and {Anczarski}, Jadyn and {Bach}, Uwe and {Baganoff}, Frederick K. and {Beaudoin}, Christopher and {Benson}, Bradford A. and {Berthold}, Ryan and {Blanchard}, Jay M. and {Blundell}, Ray and {Bustamente}, Sandra and {Cappallo}, Roger and {Castillo-Dom{\'\i}nguez}, Edgar and {Chang}, Chih-Cheng and {Chang}, Shu-Hao and {Chang}, Song-Chu and {Chen}, Chung-Chen and {Chilson}, Ryan and {Chuter}, Tim C. and {C{\'o}rdova Rosado}, Rodrigo and {Coulson}, Iain M. and {Crawford}, Thomas M. and {Crowley}, Joseph and {David}, John and {Derome}, Mark and {Dexter}, Matthew and {Dornbusch}, Sven and {Dudevoir}, Kevin A. and {Dzib}, Sergio A. and {Eckart}, Andreas and {Eckert}, Chris and {Erickson}, Neal R. and {Everett}, Wendeline B. and {Faber}, Aaron and {Farah}, Joseph R. and {Fath}, Vernon and {Folkers}, Thomas W. and {Forbes}, David C. and {Freund}, Robert and {G{\'o}mez-Ruiz}, Arturo I. and {Gale}, David M. and {Gao}, Feng and {Geertsema}, Gertie and {Graham}, David A. and {Greer}, Christopher H. and {Grosslein}, Ronald and {Gueth}, Fr{\'e}d{\'e}ric and {Haggard}, Daryl and {Halverson}, Nils W. and {Han}, Chih-Chiang and {Han}, Kuo-Chang and {Hao}, Jinchi and {Hasegawa}, Yutaka and {Henning}, Jason W. and {Hern{\'a}ndez-G{\'o}mez}, Antonio and {Herrero-Illana}, Rub{\'e}n and {Heyminck}, Stefan and {Hirota}, Akihiko and {Hoge}, James and {Huang}, Yau-De and {Impellizzeri}, C.~M. Violette and {Jiang}, Homin and {Kamble}, Atish and {Keisler}, Ryan and {Kimura}, Kimihiro and {Kono}, Yusuke and {Kubo}, Derek and {Kuroda}, John and {Lacasse}, Richard and {Laing}, Robert A. and {Leitch}, Erik M. and {Li}, Chao-Te and {Lin}, Lupin C. -C. and {Liu}, Ching-Tang and {Liu}, Kuan-Yu and {Lu}, Li-Ming and {Marson}, Ralph G. and {Martin-Cocher}, Pierre L. and {Massingill}, Kyle D. and {Matulonis}, Callie and {McColl}, Martin P. and {McWhirter}, Stephen R. and {Messias}, Hugo and {Meyer-Zhao}, Zheng and {Michalik}, Daniel and {Monta{\~n}a}, Alfredo and {Montgomerie}, William and {Mora-Klein}, Matias and {Muders}, Dirk and {Nadolski}, Andrew and {Navarro}, Santiago and {Neilsen}, Joseph and {Nguyen}, Chi H. and {Nishioka}, Hiroaki and {Norton}, Timothy and {Nowak}, Michael A. and {Nystrom}, George and {Ogawa}, Hideo and {Oshiro}, Peter and {Oyama}, Tomoaki and {Parsons}, Harriet and {Paine}, Scott N. and {Pe{\~n}alver}, Juan and {Phillips}, Neil M. and {Poirier}, Michael and {Pradel}, Nicolas and {Primiani}, Rurik A. and {Raffin}, Philippe A. and {Rahlin}, Alexandra S. and {Reiland}, George and {Risacher}, Christopher and {Ruiz}, Ignacio and {S{\'a}ez-Mada{\'\i}n}, Alejandro F. and {Sassella}, Remi and {Schellart}, Pim and {Shaw}, Paul and {Silva}, Kevin M. and {Shiokawa}, Hotaka and {Smith}, David R. and {Snow}, William and {Souccar}, Kamal and {Sousa}, Don and {Sridharan}, T.~K. and {Srinivasan}, Ranjani and {Stahm}, William and {Stark}, Anthony A. and {Story}, Kyle and {Timmer}, Sjoerd T. and {Vertatschitsch}, Laura and {Walther}, Craig and {Wei}, Ta-Shun and {Whitehorn}, Nathan and {Whitney}, Alan R. and {Woody}, David P. and {Wouterloot}, Jan G.~A. and {Wright}, Melvin and {Yamaguchi}, Paul and {Yu}, Chen-Yu and {Zeballos}, Milagros and {Zhang}, Shuo and {Ziurys}, Lucy},
        title = "{First M87 Event Horizon Telescope Results. I. The Shadow of the Supermassive Black Hole}",
      journal = {\apjl},
         year = 2019,
        month = apr,
       volume = {875},
       number = {1},
          eid = {L1},
        pages = {L1},
          doi = {10.3847/2041-8213/ab0ec7},
archivePrefix = {arXiv},
       eprint = {1906.11238},
 primaryClass = {astro-ph.GA},
       adsurl = {https://ui.adsabs.harvard.edu/abs/2019ApJ...875L...1E}
}

@ARTICLE{M87PaperII,
       author = {{Event Horizon Telescope Collaboration} and {Akiyama}, Kazunori and {Alberdi}, Antxon and {Alef}, Walter and {Asada}, Keiichi and {Azulay}, Rebecca and {Baczko}, Anne-Kathrin and {Ball}, David and {Balokovi{\'c}}, Mislav and {Barrett}, John and {Bintley}, Dan and {Blackburn}, Lindy and {Boland}, Wilfred and {Bouman}, Katherine L. and {Bower}, Geoffrey C. and {Bremer}, Michael and {Brinkerink}, Christiaan D. and {Brissenden}, Roger and {Britzen}, Silke and {Broderick}, Avery E. and {Broguiere}, Dominique and {Bronzwaer}, Thomas and {Byun}, Do-Young and {Carlstrom}, John E. and {Chael}, Andrew and {Chan}, Chi-kwan and {Chatterjee}, Shami and {Chatterjee}, Koushik and {Chen}, Ming-Tang and {Chen}, Yongjun and {Cho}, Ilje and {Christian}, Pierre and {Conway}, John E. and {Cordes}, James M. and {Crew}, Geoffrey B. and {Cui}, Yuzhu and {Davelaar}, Jordy and {De Laurentis}, Mariafelicia and {Deane}, Roger and {Dempsey}, Jessica and {Desvignes}, Gregory and {Dexter}, Jason and {Doeleman}, Sheperd S. and {Eatough}, Ralph P. and {Falcke}, Heino and {Fish}, Vincent L. and {Fomalont}, Ed and {Fraga-Encinas}, Raquel and {Friberg}, Per and {Fromm}, Christian M. and {G{\'o}mez}, Jos{\'e} L. and {Galison}, Peter and {Gammie}, Charles F. and {Garc{\'\i}a}, Roberto and {Gentaz}, Olivier and {Georgiev}, Boris and {Goddi}, Ciriaco and {Gold}, Roman and {Gu}, Minfeng and {Gurwell}, Mark and {Hada}, Kazuhiro and {Hecht}, Michael H. and {Hesper}, Ronald and {Ho}, Luis C. and {Ho}, Paul and {Honma}, Mareki and {Huang}, Chih-Wei L. and {Huang}, Lei and {Hughes}, David H. and {Ikeda}, Shiro and {Inoue}, Makoto and {Issaoun}, Sara and {James}, David J. and {Jannuzi}, Buell T. and {Janssen}, Michael and {Jeter}, Britton and {Jiang}, Wu and {Johnson}, Michael D. and {Jorstad}, Svetlana and {Jung}, Taehyun and {Karami}, Mansour and {Karuppusamy}, Ramesh and {Kawashima}, Tomohisa and {Keating}, Garrett K. and {Kettenis}, Mark and {Kim}, Jae-Young and {Kim}, Junhan and {Kim}, Jongsoo and {Kino}, Motoki and {Koay}, Jun Yi and {Koch}, Patrick M. and {Koyama}, Shoko and {Kramer}, Michael and {Kramer}, Carsten and {Krichbaum}, Thomas P. and {Kuo}, Cheng-Yu and {Lauer}, Tod R. and {Lee}, Sang-Sung and {Li}, Yan-Rong and {Li}, Zhiyuan and {Lindqvist}, Michael and {Liu}, Kuo and {Liuzzo}, Elisabetta and {Lo}, Wen-Ping and {Lobanov}, Andrei P. and {Loinard}, Laurent and {Lonsdale}, Colin and {Lu}, Ru-Sen and {MacDonald}, Nicholas R. and {Mao}, Jirong and {Markoff}, Sera and {Marrone}, Daniel P. and {Marscher}, Alan P. and {Mart{\'\i}-Vidal}, Iv{\'a}n and {Matsushita}, Satoki and {Matthews}, Lynn D. and {Medeiros}, Lia and {Menten}, Karl M. and {Mizuno}, Yosuke and {Mizuno}, Izumi and {Moran}, James M. and {Moriyama}, Kotaro and {Moscibrodzka}, Monika and {M{\"u}ller}, Cornelia and {Nagai}, Hiroshi and {Nagar}, Neil M. and {Nakamura}, Masanori and {Narayan}, Ramesh and {Narayanan}, Gopal and {Natarajan}, Iniyan and {Neri}, Roberto and {Ni}, Chunchong and {Noutsos}, Aristeidis and {Okino}, Hiroki and {Olivares}, H{\'e}ctor and {Ortiz-Le{\'o}n}, Gisela N. and {Oyama}, Tomoaki and {{\"O}zel}, Feryal and {Palumbo}, Daniel C.~M. and {Patel}, Nimesh and {Pen}, Ue-Li and {Pesce}, Dominic W. and {Pi{\'e}tu}, Vincent and {Plambeck}, Richard and {PopStefanija}, Aleksandar and {Porth}, Oliver and {Prather}, Ben and {Preciado-L{\'o}pez}, Jorge A. and {Psaltis}, Dimitrios and {Pu}, Hung-Yi and {Ramakrishnan}, Venkatessh and {Rao}, Ramprasad and {Rawlings}, Mark G. and {Raymond}, Alexander W. and {Rezzolla}, Luciano and {Ripperda}, Bart and {Roelofs}, Freek and {Rogers}, Alan and {Ros}, Eduardo and {Rose}, Mel and {Roshanineshat}, Arash and {Rottmann}, Helge and {Roy}, Alan L. and {Ruszczyk}, Chet and {Ryan}, Benjamin R. and {Rygl}, Kazi L.~J. and {S{\'a}nchez}, Salvador and {S{\'a}nchez-Arguelles}, David and {Sasada}, Mahito and {Savolainen}, Tuomas and {Schloerb}, F. Peter and {Schuster}, Karl-Friedrich and {Shao}, Lijing and {Shen}, Zhiqiang and {Small}, Des and {Sohn}, Bong Won and {SooHoo}, Jason and {Tazaki}, Fumie and {Tiede}, Paul and {Tilanus}, Remo P.~J. and {Titus}, Michael and {Toma}, Kenji and {Torne}, Pablo and {Trent}, Tyler and {Trippe}, Sascha and {Tsuda}, Shuichiro and {van Bemmel}, Ilse and {van Langevelde}, Huib Jan and {van Rossum}, Daniel R. and {Wagner}, Jan and {Wardle}, John and {Weintroub}, Jonathan and {Wex}, Norbert and {Wharton}, Robert and {Wielgus}, Maciek and {Wong}, George N. and {Wu}, Qingwen and {Young}, Andr{\'e} and {Young}, Ken and {Younsi}, Ziri and {Yuan}, Feng and {Yuan}, Ye-Fei and {Zensus}, J. Anton and {Zhao}, Guangyao and {Zhao}, Shan-Shan and {Zhu}, Ziyan and {Algaba}, Juan-Carlos and {Allardi}, Alexander and {Amestica}, Rodrigo and {Bach}, Uwe and {Beaudoin}, Christopher and {Benson}, Bradford A. and {Berthold}, Ryan and {Blanchard}, Jay M. and {Blundell}, Ray and {Bustamente}, Sandra and {Cappallo}, Roger and {Castillo-Dom{\'\i}nguez}, Edgar and {Chang}, Chih-Cheng and {Chang}, Shu-Hao and {Chang}, Song-Chu and {Chen}, Chung-Chen and {Chilson}, Ryan and {Chuter}, Tim C. and {C{\'o}rdova Rosado}, Rodrigo and {Coulson}, Iain M. and {Crawford}, Thomas M. and {Crowley}, Joseph and {David}, John and {Derome}, Mark and {Dexter}, Matthew and {Dornbusch}, Sven and {Dudevoir}, Kevin A. and {Dzib}, Sergio A. and {Eckert}, Chris and {Erickson}, Neal R. and {Everett}, Wendeline B. and {Faber}, Aaron and {Farah}, Joseph R. and {Fath}, Vernon and {Folkers}, Thomas W. and {Forbes}, David C. and {Freund}, Robert and {G{\'o}mez-Ruiz}, Arturo I. and {Gale}, David M. and {Gao}, Feng and {Geertsema}, Gertie and {Graham}, David A. and {Greer}, Christopher H. and {Grosslein}, Ronald and {Gueth}, Fr{\'e}d{\'e}ric and {Halverson}, Nils W. and {Han}, Chih-Chiang and {Han}, Kuo-Chang and {Hao}, Jinchi and {Hasegawa}, Yutaka and {Henning}, Jason W. and {Hern{\'a}ndez-G{\'o}mez}, Antonio and {Herrero-Illana}, Rub{\'e}n and {Heyminck}, Stefan and {Hirota}, Akihiko and {Hoge}, James and {Huang}, Yau-De and {Impellizzeri}, C.~M. Violette and {Jiang}, Homin and {Kamble}, Atish and {Keisler}, Ryan and {Kimura}, Kimihiro and {Kono}, Yusuke and {Kubo}, Derek and {Kuroda}, John and {Lacasse}, Richard and {Laing}, Robert A. and {Leitch}, Erik M. and {Li}, Chao-Te and {Lin}, Lupin C. -C. and {Liu}, Ching-Tang and {Liu}, Kuan-Yu and {Lu}, Li-Ming and {Marson}, Ralph G. and {Martin-Cocher}, Pierre L. and {Massingill}, Kyle D. and {Matulonis}, Callie and {McColl}, Martin P. and {McWhirter}, Stephen R. and {Messias}, Hugo and {Meyer-Zhao}, Zheng and {Michalik}, Daniel and {Monta{\~n}a}, Alfredo and {Montgomerie}, William and {Mora-Klein}, Matias and {Muders}, Dirk and {Nadolski}, Andrew and {Navarro}, Santiago and {Nguyen}, Chi H. and {Nishioka}, Hiroaki and {Norton}, Timothy and {Nystrom}, George and {Ogawa}, Hideo and {Oshiro}, Peter and {Oyama}, Tomoaki and {Padin}, Stephen and {Parsons}, Harriet and {Paine}, Scott N. and {Pe{\~n}alver}, Juan and {Phillips}, Neil M. and {Poirier}, Michael and {Pradel}, Nicolas and {Primiani}, Rurik A. and {Raffin}, Philippe A. and {Rahlin}, Alexandra S. and {Reiland}, George and {Risacher}, Christopher and {Ruiz}, Ignacio and {S{\'a}ez-Mada{\'\i}n}, Alejandro F. and {Sassella}, Remi and {Schellart}, Pim and {Shaw}, Paul and {Silva}, Kevin M. and {Shiokawa}, Hotaka and {Smith}, David R. and {Snow}, William and {Souccar}, Kamal and {Sousa}, Don and {Sridharan}, T.~K. and {Srinivasan}, Ranjani and {Stahm}, William and {Stark}, Antony A. and {Story}, Kyle and {Timmer}, Sjoerd T. and {Vertatschitsch}, Laura and {Walther}, Craig and {Wei}, Ta-Shun and {Whitehorn}, Nathan and {Whitney}, Alan R. and {Woody}, David P. and {Wouterloot}, Jan G.~A. and {Wright}, Melvin and {Yamaguchi}, Paul and {Yu}, Chen-Yu and {Zeballos}, Milagros and {Ziurys}, Lucy},
        title = "{First M87 Event Horizon Telescope Results. II. Array and Instrumentation}",
      journal = {\apjl},
         year = 2019,
        month = apr,
       volume = {875},
       number = {1},
          eid = {L2},
        pages = {L2},
          doi = {10.3847/2041-8213/ab0c96},
archivePrefix = {arXiv},
       eprint = {1906.11239},
 primaryClass = {astro-ph.IM},
       adsurl = {https://ui.adsabs.harvard.edu/abs/2019ApJ...875L...2E}
}

@ARTICLE{M87PaperIII,
       author = {{Event Horizon Telescope Collaboration} and {Akiyama}, Kazunori and {Alberdi}, Antxon and {Alef}, Walter and {Asada}, Keiichi and {Azulay}, Rebecca and {Baczko}, Anne-Kathrin and {Ball}, David and {Balokovi{\'c}}, Mislav and {Barrett}, John and {Bintley}, Dan and {Blackburn}, Lindy and {Boland}, Wilfred and {Bouman}, Katherine L. and {Bower}, Geoffrey C. and {Bremer}, Michael and {Brinkerink}, Christiaan D. and {Brissenden}, Roger and {Britzen}, Silke and {Broderick}, Avery E. and {Broguiere}, Dominique and {Bronzwaer}, Thomas and {Byun}, Do-Young and {Carlstrom}, John E. and {Chael}, Andrew and {Chan}, Chi-kwan and {Chatterjee}, Shami and {Chatterjee}, Koushik and {Chen}, Ming-Tang and {Chen}, Yongjun and {Cho}, Ilje and {Christian}, Pierre and {Conway}, John E. and {Cordes}, James M. and {Crew}, Geoffrey B. and {Cui}, Yuzhu and {Davelaar}, Jordy and {De Laurentis}, Mariafelicia and {Deane}, Roger and {Dempsey}, Jessica and {Desvignes}, Gregory and {Dexter}, Jason and {Doeleman}, Sheperd S. and {Eatough}, Ralph P. and {Falcke}, Heino and {Fish}, Vincent L. and {Fomalont}, Ed and {Fraga-Encinas}, Raquel and {Friberg}, Per and {Fromm}, Christian M. and {G{\'o}mez}, Jos{\'e} L. and {Galison}, Peter and {Gammie}, Charles F. and {Garc{\'\i}a}, Roberto and {Gentaz}, Olivier and {Georgiev}, Boris and {Goddi}, Ciriaco and {Gold}, Roman and {Gu}, Minfeng and {Gurwell}, Mark and {Hada}, Kazuhiro and {Hecht}, Michael H. and {Hesper}, Ronald and {Ho}, Luis C. and {Ho}, Paul and {Honma}, Mareki and {Huang}, Chih-Wei L. and {Huang}, Lei and {Hughes}, David H. and {Ikeda}, Shiro and {Inoue}, Makoto and {Issaoun}, Sara and {James}, David J. and {Jannuzi}, Buell T. and {Janssen}, Michael and {Jeter}, Britton and {Jiang}, Wu and {Johnson}, Michael D. and {Jorstad}, Svetlana and {Jung}, Taehyun and {Karami}, Mansour and {Karuppusamy}, Ramesh and {Kawashima}, Tomohisa and {Keating}, Garrett K. and {Kettenis}, Mark and {Kim}, Jae-Young and {Kim}, Junhan and {Kim}, Jongsoo and {Kino}, Motoki and {Koay}, Jun Yi and {Koch}, Patrick M. and {Koyama}, Shoko and {Kramer}, Michael and {Kramer}, Carsten and {Krichbaum}, Thomas P. and {Kuo}, Cheng-Yu and {Lauer}, Tod R. and {Lee}, Sang-Sung and {Li}, Yan-Rong and {Li}, Zhiyuan and {Lindqvist}, Michael and {Liu}, Kuo and {Liuzzo}, Elisabetta and {Lo}, Wen-Ping and {Lobanov}, Andrei P. and {Loinard}, Laurent and {Lonsdale}, Colin and {Lu}, Ru-Sen and {MacDonald}, Nicholas R. and {Mao}, Jirong and {Markoff}, Sera and {Marrone}, Daniel P. and {Marscher}, Alan P. and {Mart{\'\i}-Vidal}, Iv{\'a}n and {Matsushita}, Satoki and {Matthews}, Lynn D. and {Medeiros}, Lia and {Menten}, Karl M. and {Mizuno}, Yosuke and {Mizuno}, Izumi and {Moran}, James M. and {Moriyama}, Kotaro and {Moscibrodzka}, Monika and {M{\"u}ller}, Cornelia and {Nagai}, Hiroshi and {Nagar}, Neil M. and {Nakamura}, Masanori and {Narayan}, Ramesh and {Narayanan}, Gopal and {Natarajan}, Iniyan and {Neri}, Roberto and {Ni}, Chunchong and {Noutsos}, Aristeidis and {Okino}, Hiroki and {Olivares}, H{\'e}ctor and {Ortiz-Le{\'o}n}, Gisela N. and {Oyama}, Tomoaki and {{\"O}zel}, Feryal and {Palumbo}, Daniel C.~M. and {Patel}, Nimesh and {Pen}, Ue-Li and {Pesce}, Dominic W. and {Pi{\'e}tu}, Vincent and {Plambeck}, Richard and {PopStefanija}, Aleksandar and {Porth}, Oliver and {Prather}, Ben and {Preciado-L{\'o}pez}, Jorge A. and {Psaltis}, Dimitrios and {Pu}, Hung-Yi and {Ramakrishnan}, Venkatessh and {Rao}, Ramprasad and {Rawlings}, Mark G. and {Raymond}, Alexander W. and {Rezzolla}, Luciano and {Ripperda}, Bart and {Roelofs}, Freek and {Rogers}, Alan and {Ros}, Eduardo and {Rose}, Mel and {Roshanineshat}, Arash and {Rottmann}, Helge and {Roy}, Alan L. and {Ruszczyk}, Chet and {Ryan}, Benjamin R. and {Rygl}, Kazi L.~J. and {S{\'a}nchez}, Salvador and {S{\'a}nchez-Arguelles}, David and {Sasada}, Mahito and {Savolainen}, Tuomas and {Schloerb}, F. Peter and {Schuster}, Karl-Friedrich and {Shao}, Lijing and {Shen}, Zhiqiang and {Small}, Des and {Sohn}, Bong Won and {SooHoo}, Jason and {Tazaki}, Fumie and {Tiede}, Paul and {Tilanus}, Remo P.~J. and {Titus}, Michael and {Toma}, Kenji and {Torne}, Pablo and {Trent}, Tyler and {Trippe}, Sascha and {Tsuda}, Shuichiro and {van Bemmel}, Ilse and {van Langevelde}, Huib Jan and {van Rossum}, Daniel R. and {Wagner}, Jan and {Wardle}, John and {Weintroub}, Jonathan and {Wex}, Norbert and {Wharton}, Robert and {Wielgus}, Maciek and {Wong}, George N. and {Wu}, Qingwen and {Young}, Andr{\'e} and {Young}, Ken and {Younsi}, Ziri and {Yuan}, Feng and {Yuan}, Ye-Fei and {Zensus}, J. Anton and {Zhao}, Guangyao and {Zhao}, Shan-Shan and {Zhu}, Ziyan and {Cappallo}, Roger and {Farah}, Joseph R. and {Folkers}, Thomas W. and {Meyer-Zhao}, Zheng and {Michalik}, Daniel and {Nadolski}, Andrew and {Nishioka}, Hiroaki and {Pradel}, Nicolas and {Primiani}, Rurik A. and {Souccar}, Kamal and {Vertatschitsch}, Laura and {Yamaguchi}, Paul},
        title = "{First M87 Event Horizon Telescope Results. III. Data Processing and Calibration}",
      journal = {\apjl},
         year = 2019,
        month = apr,
       volume = {875},
       number = {1},
          eid = {L3},
        pages = {L3},
          doi = {10.3847/2041-8213/ab0c57},
archivePrefix = {arXiv},
       eprint = {1906.11240},
 primaryClass = {astro-ph.GA},
       adsurl = {https://ui.adsabs.harvard.edu/abs/2019ApJ...875L...3E}
}

@ARTICLE{M87PaperIV,
       author = {{Event Horizon Telescope Collaboration} and {Akiyama}, Kazunori and {Alberdi}, Antxon and {Alef}, Walter and {Asada}, Keiichi and {Azulay}, Rebecca and {Baczko}, Anne-Kathrin and {Ball}, David and {Balokovi{\'c}}, Mislav and {Barrett}, John and {Bintley}, Dan and {Blackburn}, Lindy and {Boland}, Wilfred and {Bouman}, Katherine L. and {Bower}, Geoffrey C. and {Bremer}, Michael and {Brinkerink}, Christiaan D. and {Brissenden}, Roger and {Britzen}, Silke and {Broderick}, Avery E. and {Broguiere}, Dominique and {Bronzwaer}, Thomas and {Byun}, Do-Young and {Carlstrom}, John E. and {Chael}, Andrew and {Chan}, Chi-kwan and {Chatterjee}, Shami and {Chatterjee}, Koushik and {Chen}, Ming-Tang and {Chen}, Yongjun and {Cho}, Ilje and {Christian}, Pierre and {Conway}, John E. and {Cordes}, James M. and {Crew}, Geoffrey B. and {Cui}, Yuzhu and {Davelaar}, Jordy and {De Laurentis}, Mariafelicia and {Deane}, Roger and {Dempsey}, Jessica and {Desvignes}, Gregory and {Dexter}, Jason and {Doeleman}, Sheperd S. and {Eatough}, Ralph P. and {Falcke}, Heino and {Fish}, Vincent L. and {Fomalont}, Ed and {Fraga-Encinas}, Raquel and {Freeman}, William T. and {Friberg}, Per and {Fromm}, Christian M. and {G{\'o}mez}, Jos{\'e} L. and {Galison}, Peter and {Gammie}, Charles F. and {Garc{\'\i}a}, Roberto and {Gentaz}, Olivier and {Georgiev}, Boris and {Goddi}, Ciriaco and {Gold}, Roman and {Gu}, Minfeng and {Gurwell}, Mark and {Hada}, Kazuhiro and {Hecht}, Michael H. and {Hesper}, Ronald and {Ho}, Luis C. and {Ho}, Paul and {Honma}, Mareki and {Huang}, Chih-Wei L. and {Huang}, Lei and {Hughes}, David H. and {Ikeda}, Shiro and {Inoue}, Makoto and {Issaoun}, Sara and {James}, David J. and {Jannuzi}, Buell T. and {Janssen}, Michael and {Jeter}, Britton and {Jiang}, Wu and {Johnson}, Michael D. and {Jorstad}, Svetlana and {Jung}, Taehyun and {Karami}, Mansour and {Karuppusamy}, Ramesh and {Kawashima}, Tomohisa and {Keating}, Garrett K. and {Kettenis}, Mark and {Kim}, Jae-Young and {Kim}, Junhan and {Kim}, Jongsoo and {Kino}, Motoki and {Koay}, Jun Yi and {Koch}, Patrick M. and {Koyama}, Shoko and {Kramer}, Michael and {Kramer}, Carsten and {Krichbaum}, Thomas P. and {Kuo}, Cheng-Yu and {Lauer}, Tod R. and {Lee}, Sang-Sung and {Li}, Yan-Rong and {Li}, Zhiyuan and {Lindqvist}, Michael and {Liu}, Kuo and {Liuzzo}, Elisabetta and {Lo}, Wen-Ping and {Lobanov}, Andrei P. and {Loinard}, Laurent and {Lonsdale}, Colin and {Lu}, Ru-Sen and {MacDonald}, Nicholas R. and {Mao}, Jirong and {Markoff}, Sera and {Marrone}, Daniel P. and {Marscher}, Alan P. and {Mart{\'\i}-Vidal}, Iv{\'a}n and {Matsushita}, Satoki and {Matthews}, Lynn D. and {Medeiros}, Lia and {Menten}, Karl M. and {Mizuno}, Yosuke and {Mizuno}, Izumi and {Moran}, James M. and {Moriyama}, Kotaro and {Moscibrodzka}, Monika and {M{\"u}ller}, Cornelia and {Nagai}, Hiroshi and {Nagar}, Neil M. and {Nakamura}, Masanori and {Narayan}, Ramesh and {Narayanan}, Gopal and {Natarajan}, Iniyan and {Neri}, Roberto and {Ni}, Chunchong and {Noutsos}, Aristeidis and {Okino}, Hiroki and {Olivares}, H{\'e}ctor and {Oyama}, Tomoaki and {{\"O}zel}, Feryal and {Palumbo}, Daniel C.~M. and {Patel}, Nimesh and {Pen}, Ue-Li and {Pesce}, Dominic W. and {Pi{\'e}tu}, Vincent and {Plambeck}, Richard and {PopStefanija}, Aleksandar and {Porth}, Oliver and {Prather}, Ben and {Preciado-L{\'o}pez}, Jorge A. and {Psaltis}, Dimitrios and {Pu}, Hung-Yi and {Ramakrishnan}, Venkatessh and {Rao}, Ramprasad and {Rawlings}, Mark G. and {Raymond}, Alexander W. and {Rezzolla}, Luciano and {Ripperda}, Bart and {Roelofs}, Freek and {Rogers}, Alan and {Ros}, Eduardo and {Rose}, Mel and {Roshanineshat}, Arash and {Rottmann}, Helge and {Roy}, Alan L. and {Ruszczyk}, Chet and {Ryan}, Benjamin R. and {Rygl}, Kazi L.~J. and {S{\'a}nchez}, Salvador and {S{\'a}nchez-Arguelles}, David and {Sasada}, Mahito and {Savolainen}, Tuomas and {Schloerb}, F. Peter and {Schuster}, Karl-Friedrich and {Shao}, Lijing and {Shen}, Zhiqiang and {Small}, Des and {Sohn}, Bong Won and {SooHoo}, Jason and {Tazaki}, Fumie and {Tiede}, Paul and {Tilanus}, Remo P.~J. and {Titus}, Michael and {Toma}, Kenji and {Torne}, Pablo and {Trent}, Tyler and {Trippe}, Sascha and {Tsuda}, Shuichiro and {van Bemmel}, Ilse and {van Langevelde}, Huib Jan and {van Rossum}, Daniel R. and {Wagner}, Jan and {Wardle}, John and {Weintroub}, Jonathan and {Wex}, Norbert and {Wharton}, Robert and {Wielgus}, Maciek and {Wong}, George N. and {Wu}, Qingwen and {Young}, Andr{\'e} and {Young}, Ken and {Younsi}, Ziri and {Yuan}, Feng and {Yuan}, Ye-Fei and {Zensus}, J. Anton and {Zhao}, Guangyao and {Zhao}, Shan-Shan and {Zhu}, Ziyan and {Farah}, Joseph R. and {Meyer-Zhao}, Zheng and {Michalik}, Daniel and {Nadolski}, Andrew and {Nishioka}, Hiroaki and {Pradel}, Nicolas and {Primiani}, Rurik A. and {Souccar}, Kamal and {Vertatschitsch}, Laura and {Yamaguchi}, Paul},
        title = "{First M87 Event Horizon Telescope Results. IV. Imaging the Central Supermassive Black Hole}",
      journal = {\apjl},
         year = 2019,
        month = apr,
       volume = {875},
       number = {1},
          eid = {L4},
        pages = {L4},
          doi = {10.3847/2041-8213/ab0e85},
archivePrefix = {arXiv},
       eprint = {1906.11241},
 primaryClass = {astro-ph.GA},
       adsurl = {https://ui.adsabs.harvard.edu/abs/2019ApJ...875L...4E}
}

@ARTICLE{M87PaperV,
       author = {{Event Horizon Telescope Collaboration} and {Akiyama}, Kazunori and {Alberdi}, Antxon and {Alef}, Walter and {Asada}, Keiichi and {Azulay}, Rebecca and {Baczko}, Anne-Kathrin and {Ball}, David and {Balokovi{\'c}}, Mislav and {Barrett}, John and {Bintley}, Dan and {Blackburn}, Lindy and {Boland}, Wilfred and {Bouman}, Katherine L. and {Bower}, Geoffrey C. and {Bremer}, Michael and {Brinkerink}, Christiaan D. and {Brissenden}, Roger and {Britzen}, Silke and {Broderick}, Avery E. and {Broguiere}, Dominique and {Bronzwaer}, Thomas and {Byun}, Do-Young and {Carlstrom}, John E. and {Chael}, Andrew and {Chan}, Chi-kwan and {Chatterjee}, Shami and {Chatterjee}, Koushik and {Chen}, Ming-Tang and {Chen}, Yongjun and {Cho}, Ilje and {Christian}, Pierre and {Conway}, John E. and {Cordes}, James M. and {Crew}, Geoffrey B. and {Cui}, Yuzhu and {Davelaar}, Jordy and {De Laurentis}, Mariafelicia and {Deane}, Roger and {Dempsey}, Jessica and {Desvignes}, Gregory and {Dexter}, Jason and {Doeleman}, Sheperd S. and {Eatough}, Ralph P. and {Falcke}, Heino and {Fish}, Vincent L. and {Fomalont}, Ed and {Fraga-Encinas}, Raquel and {Friberg}, Per and {Fromm}, Christian M. and {G{\'o}mez}, Jos{\'e} L. and {Galison}, Peter and {Gammie}, Charles F. and {Garc{\'\i}a}, Roberto and {Gentaz}, Olivier and {Georgiev}, Boris and {Goddi}, Ciriaco and {Gold}, Roman and {Gu}, Minfeng and {Gurwell}, Mark and {Hada}, Kazuhiro and {Hecht}, Michael H. and {Hesper}, Ronald and {Ho}, Luis C. and {Ho}, Paul and {Honma}, Mareki and {Huang}, Chih-Wei L. and {Huang}, Lei and {Hughes}, David H. and {Ikeda}, Shiro and {Inoue}, Makoto and {Issaoun}, Sara and {James}, David J. and {Jannuzi}, Buell T. and {Janssen}, Michael and {Jeter}, Britton and {Jiang}, Wu and {Johnson}, Michael D. and {Jorstad}, Svetlana and {Jung}, Taehyun and {Karami}, Mansour and {Karuppusamy}, Ramesh and {Kawashima}, Tomohisa and {Keating}, Garrett K. and {Kettenis}, Mark and {Kim}, Jae-Young and {Kim}, Junhan and {Kim}, Jongsoo and {Kino}, Motoki and {Koay}, Jun Yi and {Koch}, Patrick M. and {Koyama}, Shoko and {Kramer}, Michael and {Kramer}, Carsten and {Krichbaum}, Thomas P. and {Kuo}, Cheng-Yu and {Lauer}, Tod R. and {Lee}, Sang-Sung and {Li}, Yan-Rong and {Li}, Zhiyuan and {Lindqvist}, Michael and {Liu}, Kuo and {Liuzzo}, Elisabetta and {Lo}, Wen-Ping and {Lobanov}, Andrei P. and {Loinard}, Laurent and {Lonsdale}, Colin and {Lu}, Ru-Sen and {MacDonald}, Nicholas R. and {Mao}, Jirong and {Markoff}, Sera and {Marrone}, Daniel P. and {Marscher}, Alan P. and {Mart{\'\i}-Vidal}, Iv{\'a}n and {Matsushita}, Satoki and {Matthews}, Lynn D. and {Medeiros}, Lia and {Menten}, Karl M. and {Mizuno}, Yosuke and {Mizuno}, Izumi and {Moran}, James M. and {Moriyama}, Kotaro and {Moscibrodzka}, Monika and {Mul{\ensuremath{\ddot{}}}ler}, Cornelia and {Nagai}, Hiroshi and {Nagar}, Neil M. and {Nakamura}, Masanori and {Narayan}, Ramesh and {Narayanan}, Gopal and {Natarajan}, Iniyan and {Neri}, Roberto and {Ni}, Chunchong and {Noutsos}, Aristeidis and {Okino}, Hiroki and {Olivares}, H{\'e}ctor and {Oyama}, Tomoaki and {{\"O}zel}, Feryal and {Palumbo}, Daniel C.~M. and {Patel}, Nimesh and {Pen}, Ue-Li and {Pesce}, Dominic W. and {Pi{\'e}tu}, Vincent and {Plambeck}, Richard and {PopStefanija}, Aleksandar and {Porth}, Oliver and {Prather}, Ben and {Preciado-L{\'o}pez}, Jorge A. and {Psaltis}, Dimitrios and {Pu}, Hung-Yi and {Ramakrishnan}, Venkatessh and {Rao}, Ramprasad and {Rawlings}, Mark G. and {Raymond}, Alexander W. and {Rezzolla}, Luciano and {Ripperda}, Bart and {Roelofs}, Freek and {Rogers}, Alan and {Ros}, Eduardo and {Rose}, Mel and {Roshanineshat}, Arash and {Rottmann}, Helge and {Roy}, Alan L. and {Ruszczyk}, Chet and {Ryan}, Benjamin R. and {Rygl}, Kazi L.~J. and {S{\'a}nchez}, Salvador and {S{\'a}nchez-Arguelles}, David and {Sasada}, Mahito and {Savolainen}, Tuomas and {Schloerb}, F. Peter and {Schuster}, Karl-Friedrich and {Shao}, Lijing and {Shen}, Zhiqiang and {Small}, Des and {Sohn}, Bong Won and {SooHoo}, Jason and {Tazaki}, Fumie and {Tiede}, Paul and {Tilanus}, Remo P.~J. and {Titus}, Michael and {Toma}, Kenji and {Torne}, Pablo and {Trent}, Tyler and {Trippe}, Sascha and {Tsuda}, Shuichiro and {van Bemmel}, Ilse and {van Langevelde}, Huib Jan and {van Rossum}, Daniel R. and {Wagner}, Jan and {Wardle}, John and {Weintroub}, Jonathan and {Wex}, Norbert and {Wharton}, Robert and {Wielgus}, Maciek and {Wong}, George N. and {Wu}, Qingwen and {Young}, Andr{\'e} and {Young}, Ken and {Younsi}, Ziri and {Yuan}, Feng and {Yuan}, Ye-Fei and {Zensus}, J. Anton and {Zhao}, Guangyao and {Zhao}, Shan-Shan and {Zhu}, Ziyan and {Anczarski}, Jadyn and {Baganoff}, Frederick K. and {Eckart}, Andreas and {Farah}, Joseph R. and {Haggard}, Daryl and {Meyer-Zhao}, Zheng and {Michalik}, Daniel and {Nadolski}, Andrew and {Neilsen}, Joseph and {Nishioka}, Hiroaki and {Nowak}, Michael A. and {Pradel}, Nicolas and {Primiani}, Rurik A. and {Souccar}, Kamal and {Vertatschitsch}, Laura and {Yamaguchi}, Paul and {Zhang}, Shuo},
        title = "{First M87 Event Horizon Telescope Results. V. Physical Origin of the Asymmetric Ring}",
      journal = {\apjl},
         year = 2019,
        month = apr,
       volume = {875},
       number = {1},
          eid = {L5},
        pages = {L5},
          doi = {10.3847/2041-8213/ab0f43},
archivePrefix = {arXiv},
       eprint = {1906.11242},
 primaryClass = {astro-ph.GA},
       adsurl = {https://ui.adsabs.harvard.edu/abs/2019ApJ...875L...5E}
}

@ARTICLE{M87PaperVI,
       author = {{Event Horizon Telescope Collaboration} and {Akiyama}, Kazunori and {Alberdi}, Antxon and {Alef}, Walter and {Asada}, Keiichi and {Azulay}, Rebecca and {Baczko}, Anne-Kathrin and {Ball}, David and {Balokovi{\'c}}, Mislav and {Barrett}, John and {Bintley}, Dan and {Blackburn}, Lindy and {Boland}, Wilfred and {Bouman}, Katherine L. and {Bower}, Geoffrey C. and {Bremer}, Michael and {Brinkerink}, Christiaan D. and {Brissenden}, Roger and {Britzen}, Silke and {Broderick}, Avery E. and {Broguiere}, Dominique and {Bronzwaer}, Thomas and {Byun}, Do-Young and {Carlstrom}, John E. and {Chael}, Andrew and {Chan}, Chi-kwan and {Chatterjee}, Shami and {Chatterjee}, Koushik and {Chen}, Ming-Tang and {Chen}, Yongjun and {Cho}, Ilje and {Christian}, Pierre and {Conway}, John E. and {Cordes}, James M. and {Crew}, Geoffrey B. and {Cui}, Yuzhu and {Davelaar}, Jordy and {De Laurentis}, Mariafelicia and {Deane}, Roger and {Dempsey}, Jessica and {Desvignes}, Gregory and {Dexter}, Jason and {Doeleman}, Sheperd S. and {Eatough}, Ralph P. and {Falcke}, Heino and {Fish}, Vincent L. and {Fomalont}, Ed and {Fraga-Encinas}, Raquel and {Friberg}, Per and {Fromm}, Christian M. and {G{\'o}mez}, Jos{\'e} L. and {Galison}, Peter and {Gammie}, Charles F. and {Garc{\'\i}a}, Roberto and {Gentaz}, Olivier and {Georgiev}, Boris and {Goddi}, Ciriaco and {Gold}, Roman and {Gu}, Minfeng and {Gurwell}, Mark and {Hada}, Kazuhiro and {Hecht}, Michael H. and {Hesper}, Ronald and {Ho}, Luis C. and {Ho}, Paul and {Honma}, Mareki and {Huang}, Chih-Wei L. and {Huang}, Lei and {Hughes}, David H. and {Ikeda}, Shiro and {Inoue}, Makoto and {Issaoun}, Sara and {James}, David J. and {Jannuzi}, Buell T. and {Janssen}, Michael and {Jeter}, Britton and {Jiang}, Wu and {Johnson}, Michael D. and {Jorstad}, Svetlana and {Jung}, Taehyun and {Karami}, Mansour and {Karuppusamy}, Ramesh and {Kawashima}, Tomohisa and {Keating}, Garrett K. and {Kettenis}, Mark and {Kim}, Jae-Young and {Kim}, Junhan and {Kim}, Jongsoo and {Kino}, Motoki and {Koay}, Jun Yi and {Koch}, Patrick M. and {Koyama}, Shoko and {Kramer}, Michael and {Kramer}, Carsten and {Krichbaum}, Thomas P. and {Kuo}, Cheng-Yu and {Lauer}, Tod R. and {Lee}, Sang-Sung and {Li}, Yan-Rong and {Li}, Zhiyuan and {Lindqvist}, Michael and {Liu}, Kuo and {Liuzzo}, Elisabetta and {Lo}, Wen-Ping and {Lobanov}, Andrei P. and {Loinard}, Laurent and {Lonsdale}, Colin and {Lu}, Ru-Sen and {MacDonald}, Nicholas R. and {Mao}, Jirong and {Markoff}, Sera and {Marrone}, Daniel P. and {Marscher}, Alan P. and {Mart{\'\i}-Vidal}, Iv{\'a}n and {Matsushita}, Satoki and {Matthews}, Lynn D. and {Medeiros}, Lia and {Menten}, Karl M. and {Mizuno}, Yosuke and {Mizuno}, Izumi and {Moran}, James M. and {Moriyama}, Kotaro and {Moscibrodzka}, Monika and {M{\"u}ller}, Cornelia and {Nagai}, Hiroshi and {Nagar}, Neil M. and {Nakamura}, Masanori and {Narayan}, Ramesh and {Narayanan}, Gopal and {Natarajan}, Iniyan and {Neri}, Roberto and {Ni}, Chunchong and {Noutsos}, Aristeidis and {Okino}, Hiroki and {Olivares}, H{\'e}ctor and {Oyama}, Tomoaki and {{\"O}zel}, Feryal and {Palumbo}, Daniel C.~M. and {Patel}, Nimesh and {Pen}, Ue-Li and {Pesce}, Dominic W. and {Pi{\'e}tu}, Vincent and {Plambeck}, Richard and {PopStefanija}, Aleksandar and {Porth}, Oliver and {Prather}, Ben and {Preciado-L{\'o}pez}, Jorge A. and {Psaltis}, Dimitrios and {Pu}, Hung-Yi and {Ramakrishnan}, Venkatessh and {Rao}, Ramprasad and {Rawlings}, Mark G. and {Raymond}, Alexander W. and {Rezzolla}, Luciano and {Ripperda}, Bart and {Roelofs}, Freek and {Rogers}, Alan and {Ros}, Eduardo and {Rose}, Mel and {Roshanineshat}, Arash and {Rottmann}, Helge and {Roy}, Alan L. and {Ruszczyk}, Chet and {Ryan}, Benjamin R. and {Rygl}, Kazi L.~J. and {S{\'a}nchez}, Salvador and {S{\'a}nchez-Arguelles}, David and {Sasada}, Mahito and {Savolainen}, Tuomas and {Schloerb}, F. Peter and {Schuster}, Karl-Friedrich and {Shao}, Lijing and {Shen}, Zhiqiang and {Small}, Des and {Sohn}, Bong Won and {SooHoo}, Jason and {Tazaki}, Fumie and {Tiede}, Paul and {Tilanus}, Remo P.~J. and {Titus}, Michael and {Toma}, Kenji and {Torne}, Pablo and {Trent}, Tyler and {Trippe}, Sascha and {Tsuda}, Shuichiro and {van Bemmel}, Ilse and {van Langevelde}, Huib Jan and {van Rossum}, Daniel R. and {Wagner}, Jan and {Wardle}, John and {Weintroub}, Jonathan and {Wex}, Norbert and {Wharton}, Robert and {Wielgus}, Maciek and {Wong}, George N. and {Wu}, Qingwen and {Young}, Andr{\'e} and {Young}, Ken and {Younsi}, Ziri and {Yuan}, Feng and {Yuan}, Ye-Fei and {Zensus}, J. Anton and {Zhao}, Guangyao and {Zhao}, Shan-Shan and {Zhu}, Ziyan and {Farah}, Joseph R. and {Meyer-Zhao}, Zheng and {Michalik}, Daniel and {Nadolski}, Andrew and {Nishioka}, Hiroaki and {Pradel}, Nicolas and {Primiani}, Rurik A. and {Souccar}, Kamal and {Vertatschitsch}, Laura and {Yamaguchi}, Paul},
        title = "{First M87 Event Horizon Telescope Results. VI. The Shadow and Mass of the Central Black Hole}",
      journal = {\apjl},
         year = 2019,
        month = apr,
       volume = {875},
       number = {1},
          eid = {L6},
        pages = {L6},
          doi = {10.3847/2041-8213/ab1141},
archivePrefix = {arXiv},
       eprint = {1906.11243},
 primaryClass = {astro-ph.GA},
       adsurl = {https://ui.adsabs.harvard.edu/abs/2019ApJ...875L...6E}
}

@Misc{SciPy,
  author =    {Eric Jones and Travis Oliphant and Pearu Peterson and others},
  title =     {{SciPy}: Open source scientific tools for {Python}},
  year =      {2001--},
  url = "http://www.scipy.org/"
}

@ARTICLE{Georgiev2022,
       author = {{Georgiev}, Boris and {Pesce}, Dominic W. and {Broderick}, Avery E. and {Wong}, George N. and {Dhruv}, Vedant and {Wielgus}, Maciek and {Gammie}, Charles F. and {Chan}, Chi-kwan and {Chatterjee}, Koushik and {Emami}, Razieh and {Mizuno}, Yosuke and {Gold}, Roman and {Fromm}, Christian M. and {Ricarte}, Angelo and {Yoon}, Doosoo and {Joshi}, Abhishek V. and {Prather}, Ben and {Cruz-Osorio}, Alejandro and {Johnson}, Michael D. and {Porth}, Oliver and {Olivares}, H{\'e}ctor and {Younsi}, Ziri and {Rezzolla}, Luciano and {Vos}, Jesse and {Qiu}, Richard and {Nathanail}, Antonios and {Narayan}, Ramesh and {Chael}, Andrew and {Anantua}, Richard and {Moscibrodzka}, Monika and {Akiyama}, Kazunori and {Alberdi}, Antxon and {Alef}, Walter and {Algaba}, Juan Carlos and {Asada}, Keiichi and {Azulay}, Rebecca and {Bach}, Uwe and {Baczko}, Anne-Kathrin and {Ball}, David and {Balokovi{\'c}}, Mislav and {Barrett}, John and {Baub{\"o}ck}, Michi and {Benson}, Bradford A. and {Bintley}, Dan and {Blackburn}, Lindy and {Blundell}, Raymond and {Bouman}, Katherine L. and {Bower}, Geoffrey C. and {Boyce}, Hope and {Bremer}, Michael and {Brinkerink}, Christiaan D. and {Brissenden}, Roger and {Britzen}, Silke and {Broguiere}, Dominique and {Bronzwaer}, Thomas and {Bustamante}, Sandra and {Byun}, Do-Young and {Carlstrom}, John E. and {Ceccobello}, Chiara and {Chatterjee}, Shami and {Chen}, Ming-Tang and {Chen}, Yongjun and {Cheng}, Xiaopeng and {Cho}, Ilje and {Christian}, Pierre and {Conroy}, Nicholas S. and {Conway}, John E. and {Cordes}, James M. and {Crawford}, Thomas M. and {Crew}, Geoffrey B. and {Cui}, Yuzhu and {Davelaar}, Jordy and {De Laurentis}, Mariafelicia and {Deane}, Roger and {Dempsey}, Jessica and {Desvignes}, Gregory and {Dexter}, Jason and {Doeleman}, Sheperd S. and {Dougal}, Sean and {Dzib}, Sergio A. and {Eatough}, Ralph P. and {Falcke}, Heino and {Farah}, Joseph and {Fish}, Vincent L. and {Fomalont}, Ed and {Ford}, H. Alyson and {Fraga-Encinas}, Raquel and {Freeman}, William T. and {Friberg}, Per and {Fuentes}, Antonio and {Galison}, Peter and {Garc{\'\i}a}, Roberto and {Gentaz}, Olivier and {Goddi}, Ciriaco and {G{\'o}mez-Ruiz}, Arturo I. and {G{\'o}mez}, Jos{\'e} L. and {Gu}, Minfeng and {Gurwell}, Mark and {Hada}, Kazuhiro and {Haggard}, Daryl and {Haworth}, Kari and {Hecht}, Michael H. and {Hesper}, Ronald and {Heumann}, Dirk and {Ho}, Luis C. and {Ho}, Paul and {Honma}, Mareki and {Huang}, Chih-Wei L. and {Huang}, Lei and {Hughes}, David H. and {Ikeda}, Shiro and {Impellizzeri}, C.~M. Violette and {Inoue}, Makoto and {Issaoun}, Sara and {James}, David J. and {Jannuzi}, Buell T. and {Janssen}, Michael and {Jeter}, Britton and {Jiang}, Wu and {Jim{\'e}nez-Rosales}, Alejandra and {Jorstad}, Svetlana and {Jung}, Taehyun and {Karami}, Mansour and {Karuppusamy}, Ramesh and {Kawashima}, Tomohisa and {Keating}, Garrett K. and {Kettenis}, Mark and {Kim}, Dong-Jin and {Kim}, Jae-Young and {Kim}, Jongsoo and {Kim}, Junhan and {Kino}, Motoki and {Koay}, Jun Yi and {Kocherlakota}, Prashant and {Kofuji}, Yutaro and {Koch}, Patrick M. and {Koyama}, Shoko and {Kramer}, Carsten and {Kramer}, Michael and {Krichbaum}, Thomas P. and {Kuo}, Cheng-Yu and {La Bella}, Noemi and {Lauer}, Tod R. and {Lee}, Daeyoung and {Lee}, Sang-Sung and {Lehner}, Luis and {Leung}, Po Kin and {Levis}, Aviad and {Li}, Zhiyuan and {Lico}, Rocco and {Lindahl}, Greg and {Lindqvist}, Michael and {Lisakov}, Mikhail and {Liu}, Jun and {Liu}, Kuo and {Liuzzo}, Elisabetta and {Lo}, Wen-Ping and {Lobanov}, Andrei P. and {Loinard}, Laurent and {Lonsdale}, Colin J. and {Lu}, Ru-Sen and {Mao}, Jirong and {Marchili}, Nicola and {Markoff}, Sera and {Marrone}, Daniel P. and {Marscher}, Alan P. and {Mart{\'\i}-Vidal}, Iv{\'a}n and {Matsushita}, Satoki and {Matthews}, Lynn D. and {Menten}, Karl M. and {Michalik}, Daniel and {Mizuno}, Izumi and {Moran}, James M. and {Moriyama}, Kotaro and {M{\"u}ller}, Cornelia and {Mus}, Alejandro and {Musoke}, Gibwa and {Myserlis}, Ioannis and {Nadolski}, Andrew and {Nagai}, Hiroshi and {Nagar}, Neil M. and {Nakamura}, Masanori and {Narayanan}, Gopal and {Natarajan}, Iniyan and {Navarro Fuentes}, Santiago and {Neilsen}, Joey and {Neri}, Roberto and {Ni}, Chunchong and {Noutsos}, Aristeidis and {Nowak}, Michael A. and {Oh}, Junghwan and {Okino}, Hiroki and {Ortiz-Le{\'o}n}, Gisela N. and {Oyama}, Tomoaki and {Palumbo}, Daniel C.~M. and {Paraschos}, Georgios Filippos and {Park}, Jongho and {Parsons}, Harriet and {Patel}, Nimesh and {Pen}, Ue-Li},
        title = "{A Universal Power-law Prescription for Variability from Synthetic Images of Black Hole Accretion Flows}",
      journal = {\apjl},
         year = 2022,
        month = may,
       volume = {930},
       number = {2},
          eid = {L20},
        pages = {L20},
          doi = {10.3847/2041-8213/ac65eb},
       adsurl = {https://ui.adsabs.harvard.edu/abs/2022ApJ...930L..20G}
}

@ARTICLE{PATOKA,
       author = {{Wong}, George N. and {Prather}, Ben S. and {Dhruv}, Vedant and {Ryan}, Benjamin R. and {Mo{\'s}cibrodzka}, Monika and {Chan}, Chi-kwan and {Joshi}, Abhishek V. and {Yarza}, Ricardo and {Ricarte}, Angelo and {Shiokawa}, Hotaka and {Dolence}, Joshua C. and {Noble}, Scott C. and {McKinney}, Jonathan C. and {Gammie}, Charles F.},
        title = "{PATOKA: Simulating Electromagnetic Observables of Black Hole Accretion}",
      journal = {\apjs},
         year = 2022,
        month = apr,
       volume = {259},
       number = {2},
          eid = {64},
        pages = {64},
          doi = {10.3847/1538-4365/ac582e},
archivePrefix = {arXiv},
       eprint = {2202.11721},
 primaryClass = {astro-ph.HE},
       adsurl = {https://ui.adsabs.harvard.edu/abs/2022ApJS..259...64W}
}

@ARTICLE{FM1976,
       author = {{Fishbone}, L.~G. and {Moncrief}, V.},
        title = "{Relativistic fluid disks in orbit around Kerr black holes.}",
      journal = {\apj},
         year = 1976,
        month = aug,
       volume = {207},
        pages = {962-976},
          doi = {10.1086/154565},
       adsurl = {https://ui.adsabs.harvard.edu/abs/1976ApJ...207..962F}
}

@ARTICLE{Rhigh2016,
       author = {{Mo{\'s}cibrodzka}, Monika and {Falcke}, Heino and {Shiokawa}, Hotaka},
        title = "{General relativistic magnetohydrodynamical simulations of the jet in M 87}",
      journal = {\aap},
         year = 2016,
        month = feb,
       volume = {586},
          eid = {A38},
        pages = {A38},
          doi = {10.1051/0004-6361/201526630},
archivePrefix = {arXiv},
       eprint = {1510.07243},
 primaryClass = {astro-ph.HE},
       adsurl = {https://ui.adsabs.harvard.edu/abs/2016A&A...586A..38M}
}

@ARTICLE{Yuan2014,
       author = {{Yuan}, Feng and {Narayan}, Ramesh},
        title = "{Hot Accretion Flows Around Black Holes}",
      journal = {\araa},
         year = 2014,
        month = aug,
       volume = {52},
        pages = {529-588},
          doi = {10.1146/annurev-astro-082812-141003},
archivePrefix = {arXiv},
       eprint = {1401.0586},
 primaryClass = {astro-ph.HE},
       adsurl = {https://ui.adsabs.harvard.edu/abs/2014ARA&A..52..529Y}
}

@ARTICLE{BZ1977,
       author = {{Blandford}, R.~D. and {Znajek}, R.~L.},
        title = "{Electromagnetic extraction of energy from Kerr black holes.}",
      journal = {\mnras},
         year = 1977,
        month = may,
       volume = {179},
        pages = {433-456},
          doi = {10.1093/mnras/179.3.433},
       adsurl = {https://ui.adsabs.harvard.edu/abs/1977MNRAS.179..433B}
}

@ARTICLE{BP1982,
       author = {{Blandford}, R.~D. and {Payne}, D.~G.},
        title = "{Hydromagnetic flows from accretion disks and the production of radio jets.}",
      journal = {\mnras},
         year = 1982,
        month = jun,
       volume = {199},
        pages = {883-903},
          doi = {10.1093/mnras/199.4.883},
       adsurl = {https://ui.adsabs.harvard.edu/abs/1982MNRAS.199..883B}
}

@ARTICLE{McKinney2012,
       author = {{McKinney}, Jonathan C. and {Tchekhovskoy}, Alexander and {Blandford}, Roger D.},
        title = "{General relativistic magnetohydrodynamic simulations of magnetically choked accretion flows around black holes}",
      journal = {\mnras},
         year = 2012,
        month = jul,
       volume = {423},
       number = {4},
        pages = {3083-3117},
          doi = {10.1111/j.1365-2966.2012.21074.x},
archivePrefix = {arXiv},
       eprint = {1201.4163},
 primaryClass = {astro-ph.HE},
       adsurl = {https://ui.adsabs.harvard.edu/abs/2012MNRAS.423.3083M}
}

@ARTICLE{Narayan2012,
       author = {{Narayan}, Ramesh and {S{\k{a}}dowski}, Aleksander and {Penna}, Robert F. and {Kulkarni}, Akshay K.},
        title = "{GRMHD simulations of magnetized advection-dominated accretion on a non-spinning black hole: role of outflows}",
      journal = {\mnras},
         year = 2012,
        month = nov,
       volume = {426},
       number = {4},
        pages = {3241-3259},
          doi = {10.1111/j.1365-2966.2012.22002.x},
archivePrefix = {arXiv},
       eprint = {1206.1213},
 primaryClass = {astro-ph.HE},
       adsurl = {https://ui.adsabs.harvard.edu/abs/2012MNRAS.426.3241N}
}

@ARTICLE{Curtis1918,
       author = {{Curtis}, H.~D.},
        title = "{Descriptions of 762 Nebulae and Clusters Photographed with the Crossley Reflector}",
      journal = {Publications of Lick Observatory},
         year = 1918,
        month = jan,
       volume = {13},
        pages = {9-42},
       adsurl = {https://ui.adsabs.harvard.edu/abs/1918PLicO..13....9C}
}
\bibliographystyle{aasjournalv7}

\end{document}